\documentclass[20pt,twocolumn]{IEEEtran}
\usepackage{amsmath}
\usepackage{amsthm,amssymb,amsmath,bm}
\usepackage{subfigure}
\usepackage{amsfonts}
\usepackage{epsfig}
\usepackage{algcompatible}
\usepackage{lettrine}
\usepackage{amssymb}
\usepackage{color}
\usepackage{array} 
\usepackage{transparent}
\usepackage{graphicx}
\usepackage{amsmath}
\graphicspath{{image/}}
\usepackage{epstopdf}
\usepackage[table,xcdraw]{xcolor}
\usepackage{cite}
\usepackage[utf8x]{inputenc}
\usepackage{color,soul}
\usepackage{graphicx}
\usepackage{epstopdf}
\usepackage{graphics}
\usepackage{subfigure}
\usepackage{multirow}
\usepackage{rotating}
\usepackage{graphicx}
\usepackage{tabularx}
\usepackage{array}
\usepackage{color,soul}
\usepackage{bm}
\usepackage{graphicx,dblfloatfix}
\usepackage{blindtext}

\usepackage{subfigure}
\usepackage{moreverb}
\usepackage{epsfig}
\usepackage{amsmath,amssymb,amsthm,mathrsfs,amsfonts,dsfont}
\usepackage{epstopdf}
\usepackage{adjustbox,lipsum}
\usepackage{amsfonts}
\usepackage{epsfig}
\usepackage{amssymb}
\usepackage{amsmath}
\usepackage{amsthm}
\usepackage{subfigure}
\usepackage{multirow}
\usepackage{rotating}
\usepackage{graphicx}
\usepackage{booktabs}
\usepackage{tabularx}
\usepackage{array}
\usepackage{anyfontsize}
\usepackage{color,soul}
\usepackage{graphicx,dblfloatfix}
\usepackage{epstopdf}
\usepackage{blindtext}
\usepackage{amsmath}
\usepackage{amsthm,amssymb,amsmath,bm}
\usepackage{subfigure}
\usepackage{amsfonts}
\usepackage{epsfig}
\usepackage{amssymb}
\usepackage{amsfonts}
\usepackage{amsmath}
\usepackage{cite}
\usepackage{hyperref}
\usepackage{graphicx}
\usepackage{fancyhdr}
\usepackage{subfigure}
\usepackage[subfigure]{tocloft}
\usepackage[font={small}]{caption}
\usepackage{subfigure}
\usepackage{tabularx}
\usepackage{tcolorbox}
\usepackage{cite}
\usepackage[linesnumbered,ruled,vlined]{algorithm2e}
\SetKwInput{KwInput}{Input}
\SetKwInput{KwOutput}{Output}
\usepackage{amsthm,amssymb,amsmath,bm}
\usepackage{graphicx}
\usepackage[subfigure]{tocloft}
\usepackage[font={small}]{caption}
\usepackage{subfigure}
\usepackage{tabularx}
\usepackage{cite}
\allowdisplaybreaks
\usepackage{blindtext}
\usepackage{multirow}
\usepackage{tabularray}

\IEEEdisplaynontitleabstractindextext
\IEEEpeerreviewmaketitle
\usepackage{flushend}
\IEEEdisplaynontitleabstractindextext
\IEEEpeerreviewmaketitle
\begin{document}
	\title{
		VoI-Guaranteed Task Computing for Massive IoT under Demand and Resource Uncertainties
	}
	\author{\IEEEauthorblockN{
			Ali Nouruzi,  Saeed Sheikhzadeh,  Nader Mokari, \IEEEmembership{Senior Member, IEEE}, Paeiz Azmi, \IEEEmembership{Senior Member, IEEE}, Eduard A. Jorswieck, \IEEEmembership{Fellow, IEEE}, Melike Erol-Kantarci, \IEEEmembership{Fellow, IEEE}
			\thanks{
				A. Nouruzi, S. Sheikhzadeh, N. Mokari and  P. Azmi are with the Department of Electrical and Computer Engineering,~Tarbiat Modares University,~Tehran,~Iran, Postal Code: 14115, (E-mail: \{{ali\_nouruzi}, saeed.sheikhzadeh, nader.mokari, pazmi\}@modares.ac.ir)
				%	(\textbf{Corresponding Author: Paeiz Azmi}).
				\\
				\indent
				Eduard A. Jorswieck is with TU Braunschweig, Department of Information Theory and Communication Systems, Braunschweig, Germany (E-mail: e.jorswieck@tu-braunschweig.de). 
				\\
				\indent
				Melike Erol-Kantarci is with  the School of Electrical Engineering and Computer Science, University of Ottawa, Canada (E-mail: melike.erolkantarci@uottawa.ca).
				%The work of Eduard A. Jorswieck was supported in part by the Federal Ministry of Education and Research (BMBF, Germany) through the Program of ``Souver{\"a}n. Digital. Vernetzt.'' Joint Project 6G-Research and Innovation Cluster (RIC) under Grant 16KISK031.}
		}
	}
}
\maketitle
\begin{abstract}
	In large-scale Internet of Things (IoT) deployments, efficiently allocating computing resources to IoT devices, while preserving the integrity and utility of their data, remains a critical challenge. 
	This paper introduces a novel online probabilistic model designed to handle uncertainties in both demand and resource availability within IoT networks, where the computing tasks of requesting devices (RDs) are fulfilled by serving devices (SDs). The proposed model integrates stochastic elements and formulates an optimization problem that aims to minimize the number of active serving devices required for task offloading, subject to the constraints of available computing resources.
	To further enhance decision-making, the model incorporates the concept of \textit{Value of Information (VoI)} to ensure that the informational utility of each device's data remains above a predefined threshold during task processing.
	The optimization problem is addressed using a heuristic algorithm. In scenarios where no serving device is immediately available, tasks are temporarily stored in a buffer and deferred to the next time slot, with their waiting time being tracked. This task allocation process is inspired by bin-packing algorithms, which are known for their efficiency in resource management and task scheduling.
	Moreover, the paper evaluates the performance of the proposed solution under worst-case conditions through feasibility analysis, thereby demonstrating its robustness. Two buffering strategies, First-In First-Out (FIFO) and Last-In First-Out (LIFO), are also examined to model task retrieval and execution behavior. Results show that adopting the FIFO strategy can reduce the average waiting time by approximately 50\%.
	Overall, the proposed framework provides a reliable and scalable task computing service, with each serving device capable of supporting, on average, four requesting devices under typical operating conditions.
\end{abstract}
\section{Introduction}
\subsection{State-of-the-Art and Motivation}
Due to the time-sensitive nature of tasks and the proliferation of massive internet of things (IoT) devices, the demand for computing resources to perform these tasks on servers \textcolor{black}{close to the edge of network} has increased significantly.
As a result, network operators are faced with substantial capital expenditure (Capex) and operational expenditure (Opex) costs, which are expected to become even more challenging in the future. Additionally, effectively managing the fluctuating demand for computational resources, while ensuring reliability and availability, presents a significant obstacle for networks.

Given the time-sensitive nature of IoT tasks, there is a growing need for an efficient online method that can allocate computing resources \textcolor{black}{locally}. One approach to address this challenge is to leverage the computing resources of other network users through  locally cooperative and distributed task computing. This approach can help meet the demand for computing resources and reduce device task response times.

This paper   aims to provide an online and reliable resource allocation (RA) approach that considers both demand and resource uncertainties. 
By addressing the cooperative and distributed task computing
problem, we develop a solution that effectively allocates computing resources while accounting for
uncertainties in demand and availability.
In this regard, we propose a model in which the tasks of massive IoT devices, which have uncertainty in task size, are addressed by the local users of the network that can provide computing resources.
However, uncertainty may arise in the computing capacity offered by the provider due to the inherent variability in the computing demands of different providers.
We present a closed-form equation for the level of reliability in providing resources concerning the uncertainty in demand and resources.
The two main advantages of this model are that massive IoT tasks are computed locally, which reduces delay. Additionally, due to cooperative computing by server users, the need to create a central processor with a large capacity is eliminated.
\\
Briefly, the main question addressed by this paper is:
\textit{How can we manage a network with demand and resource uncertainties in a local cooperative resource provisioning while ensuring a certain level of reliability?}
\subsection{Related Work}
\label{sec:relatedwork}
The need to enhance service reliability, resource efficiency and latency performance in large-scale IoT deployments has led to widespread study of task offloading and distributed computing in modern mobile and wireless networks. Previous studies can be broadly categorized into three main areas: firstly, resource management and reliability-oriented offloading; secondly, freshness- and value-centric task scheduling; and finally, middleware and VoI-based frameworks.

\subsection{Resource management and reliability-oriented offloading:}
A key research direction focuses on improving task reliability and balancing computational load under limited or uncertain resources. 
For instance, the authors in \cite{amer2022qos} introduced a replication-based method that enhances reliability by assigning replicas of each task to multiple servers, ensuring higher availability under unstable network conditions.
In the context of healthcare IoT (H-IoT), \cite{10388245} proposed a real-time multi-layer framework employing OFDMA and spectrum sharing to improve connectivity between medical devices and infrastructure. 
Similarly, \cite{xin2023joint} developed a heuristic resource allocation scheme achieving fair load balancing across heterogeneous edge servers, while \cite{traspadini2023real} designed a cooperative offloading model leveraging collaboration among multiple edge devices to maintain high service reliability in latency-sensitive IoT environments.
Another representative example, \cite{wang2022joagt}, formulated a joint optimization approach for cooperative resource allocation in MEC systems, aiming to minimize overall task delay and increase system throughput. 
Although these works efficiently manage computing resources, they primarily emphasize static or deterministic settings and lack explicit modeling of time-varying task utility.

\subsection{Freshness- and information-centric scheduling:}
Another research trend has explored temporal information metrics, such as the \textit{Age of Information} (AoI) and the \textit{Value of Information} (VoI), to capture the relevance of data over time. 
For instance, \cite{huang2023aoi} proposed a deep reinforcement learning (DRL) framework that jointly minimizes energy consumption and AoI in IIoT systems via the ECCO algorithm, effectively maintaining data freshness.
Extending this idea, \cite{Ren2021} formulated a VoI-based mixed-integer nonlinear programming model for optimizing process estimation and computation allocation, showing that prioritizing tasks according to VoI improves overall system utility. 
Moreover, several studies in vehicular and industrial MEC environments, such as \cite{Sun2024}, addressed hierarchical coordination of task assignment and resource management to balance load among servers (BARGAIN-MATCH algorithm), while \cite{zhang2023digital} investigated digital-twin-enabled MEC architectures for delay minimization through joint subchannel allocation and resource mapping.
However, these approaches typically adopt deterministic or heuristic scheduling policies without explicitly incorporating stochastic availability or queueing behavior that arises in dynamic IoT systems.

\subsection{VoI-based information management frameworks:}
Beyond task-level optimization, some works have explored VoI in the context of data-driven decision making and middleware design.
In underwater sensor networks (UWSNs), the authors in \cite{s18103414} introduced a VoI-driven data retrieval model where information decay is modeled exponentially as $\upsilon(t) = Ae^{-B(t-\tau_0)}$, guiding mobile sinks to prioritize high-VoI data during collection. 
This study provided one of the earliest formulations linking VoI to real-time decision making in distributed sensing.
At a higher system level, \cite{7543778} proposed SPF (Sieve, Process, and Forward), an SDN-based middleware for IoT that quantifies VoI as a multidimensional function combining priority, request frequency, timeliness, and spatial relevance. 
SPF dynamically filters and routes IoT data to reduce network congestion while preserving application-level importance.
Both works emphasize the conceptual role of VoI in prioritizing information flow; however, they do not consider stochastic computational capacity or the queueing effects that influence real-time task allocation in large-scale IoT networks.

\subsection{Discussion and research gap:}
In summary, while significant progress has been made in reliability-oriented offloading, freshness-aware scheduling, and VoI-based prioritization, existing works generally treat these dimensions in isolation. 
Most studies either optimize static offloading decisions or design middleware for data filtering, but they overlook the stochastic and temporal coupling between task aging, queuing delay, and resource uncertainty that fundamentally characterizes practical MEC-based IoT systems. 
In contrast, the present work bridges these research directions by proposing a unified probabilistic framework that integrates VoI-aware task prioritization with  bin packing, ensuring efficient and reliable resource utilization under dynamic network conditions.

To facilitate a better comparison between this work and related studies, we critically evaluate different aspects of our work and others' work in Table \ref{Tab_1}.
\begin{table*}[]
	\centering
	\caption{Comparative analysis between related works and this work.}
	\label{Tab_1}
	\renewcommand{\arraystretch}{1.3}
	\scalebox{0.9}{
		\begin{tabular}{|>{\centering\arraybackslash}p{2cm}|
				>{\centering\arraybackslash}p{3.5cm}|
				>{\centering\arraybackslash}p{5.3cm}|
				>{\centering\arraybackslash}p{5.3cm}|}
			\hline
			\rowcolor[HTML]{38FFF8}
			\textbf{Ref.} & \textbf{Solution Method} & \textbf{Main Contribution} & \textbf{Difference from This Work} \\ \hline
			
			\cite{amer2022qos} & 
			Replication-based reliability & 
			Enhances task reliability using multi-server redundancy & 
			Focuses on fault tolerance; does not incorporate task-value or stochastic modeling \\ \hline
			
			\cite{10388245} & 
			Real-time H-IoT framework & 
			Hierarchical OFDMA-based architecture for spectrum-efficient medical communications & 
			Optimizes communication; does not model task freshness or VoI \\ \hline
			
			\cite{xin2023joint} & 
			Heuristic load balancing & 
			Fair distribution of computational load among edge servers & 
			Addresses load fairness; lacks stochastic arrivals or VoI-based prioritization \\ \hline
			
			\cite{traspadini2023real} & 
			Cooperative offloading & 
			Collaborative task execution among multiple edge devices & 
			Focuses on cooperation; does not integrate queuing or task-value decay \\ \hline
			
			\cite{wang2022joagt} & 
			Cooperative resource allocation & 
			Minimizes task delay and improves throughput using heuristic allocation & 
			Latency-focused; does not include value-aware decision-making \\ \hline
			
			\cite{huang2023aoi} & 
			DRL-based AoI optimization & 
			Reduces Age of Information and energy consumption in IIoT via ECCO algorithm & 
			AoI-oriented only; this work models VoI evolution with stochastic delays \\ \hline
			
			\cite{Ren2021} & 
			Joint communication–computation optimization & 
			Employs VoI to prioritize tasks in MEC systems & 
			Deterministic application of VoI; this work integrates stochastic arrivals and queuing analysis \\ \hline
			
			\cite{Sun2024} & 
			Hierarchical VEC management & 
			Balances inter- and intra-edge loads using BARGAIN-MATCH & 
			Focuses on resource fairness; this work considers VoI, task aging, and heterogeneity \\ \hline
			
			\cite{zhang2023digital} & 
			Digital Twin–enabled MEC & 
			Reduces delay via DT replication and resource mapping & 
			Emphasizes virtual twin synchronization; does not include probabilistic task valuation \\ \hline
			
			\cite{cong2023latency} & 
			Energy–latency joint optimization & 
			Metaheuristic cloud–edge task scheduling under energy-delay trade-offs & 
			Energy-focused; this work models VoI and stochastic task dynamics \\ \hline
			
			\textbf{This Work} & 
			VoI-aware bin packing with queuing analysis & 
			Integrates stochastic task arrivals, heterogeneous computing capacity, and VoI-based prioritization & 
			Provides a unified analytical framework capturing task aging, queuing effects, and value-aware optimization in MEC \\ \hline
			
	\end{tabular}}
\end{table*}

%------------------------------------------
\subsection{Contributions}
\label{sec:contribution}

This paper presents a unified probabilistic framework for task computing and resource allocation in large-scale IoT networks, where requesting devices (RDs) offload tasks to serving devices (SDs) under uncertain resource and demand conditions. Unlike conventional methods that rely on deterministic or centralized optimization, the proposed approach models the dynamics of task arrivals, server availability, and task utility in a stochastic manner.

\begin{itemize}
	\item 	 We develop a general stochastic framework that captures the dynamics of IoT environments, including random task arrivals, variable task sizes, time-varying SD availability, and computational heterogeneity. All parameters are expressed in closed-form probabilistic distributions, enabling analytical tractability and realistic modeling of network uncertainty.

	\item A VoI-driven optimization model is introduced that explicitly couples information utility with task latency. By enforcing a minimum VoI threshold during task execution, the model ensures timely and valuable computation outcomes, making it well-suited for delay- and freshness-sensitive IoT applications.

	\item The resource allocation problem is formulated as an online bin packing process that minimizes the number of active serving devices while satisfying resource and VoI constraints. The closed-form transformation of task sizes and computing capacities enables the adoption of standard bin packing heuristics—Best-Fit, First-Fit, and Next-Fit—for near-optimal utilization efficiency.

	\item To account for temporary unavailability of SDs, a finite-buffer queuing mechanism is modeled where tasks are deferred and re-evaluated based on waiting time. FIFO and LIFO strategies are analyzed using queuing theory to quantify their effect on system delay and task freshness.

	\item Finally, analytical and simulation results jointly confirm the efficiency and scalability of the proposed framework. Under typical operating conditions, each SD can support up to four RDs with an average 50\% reduction in waiting time using FIFO scheduling. These findings verify the robustness of the model for practical deployment in smart city and industrial IoT scenarios.
	
\end{itemize}
{\small
	\textbf{\textit{Symbol Notations:}} We use $\mathcal{A}=\left\lbrace a\right\rbrace^{A}_{1}$ to represent a set with A elements. In addition, $\boldsymbol{A}=[a]_{N\times M}$ represents a $N\times M$ matrix. Moreover, Poisson$(\lambda)$ and Exp$(\bar{\lambda})$ represent the Poisson  distribution  and the Exponential distribution with mean $\lambda$ and ${1}/{\bar{\lambda}}$.
	$f_X$, $F_X$, and $\Bbb E_{X}(.)$ represent the probability density function (PDF), cumulative distribution function (CDF), and the expected value  of  the  random variable $X$.
	${\mathcal{N}}(\mu,\sigma^2)$,
	represents  normal distribution with mean $\mu$ and variance $\sigma^2$.
	Furthermore,
	${\mathcal{N^{+}}}(\mu,\sigma^2)$ represents a positive normal that is defined as 
	\begin{align}
		f(x|\mu,\sigma^{2})=
		\begin{cases}
			\frac{\phi\left(\frac{x - \mu}{\sigma}\right)}{\Phi\left(\frac{\mu}{\sigma}\right)} & \text{for } x \geq 0,
			\\
			0 & \text{for } x < 0,
		\end{cases}
	\end{align} 
	where  \(\phi\) is the  PDF  of the standard normal distribution:
	\[
	\phi(z) = \frac{1}{\sqrt{2\pi}} e^{-\frac{z^2}{2}},
	\]
	and \(\Phi\) is the CDF of the standard normal distribution:
	$\Phi(z) = \int_{-\infty}^{z} \phi(t) \, dt$.
	$\Bbb R^{+}$ and
	$\Bbb N$
	represent the set of positive real number and natural number.
	
	\begin{figure}
		\centering
		\includegraphics[width=1\linewidth]{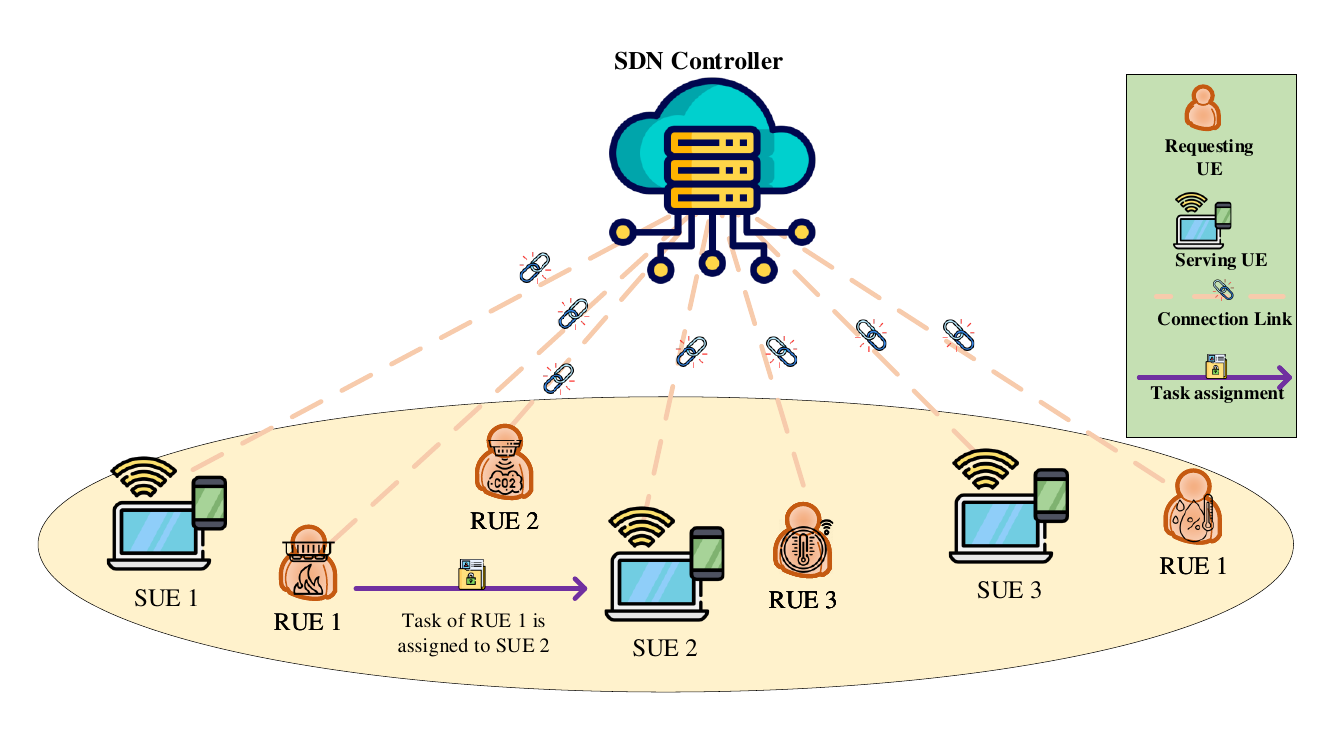}
		\caption{Cooperative task computing in a regional network. For example, the task for RD 1, contains a data related to ambient temperature control, is assigned to SD 2.}
		\label{fig:main2}
	\end{figure}
	\section{System Model}
	Consider a small district within an urban area, where a large number of internet of things (IoT) devices are spatially and uniformly distributed. These devices are categorized into two distinct groups:  {requesting devices (RDs)} and  {serving devices (SDs)}. Both RDs and SDs are assumed to follow independent and identically distributed (i.i.d.) spatial distributions. 
	\\
	RDs are characterized as devices that join the network with specific computational tasks and require external computing resources for task execution. In contrast, SDs are capable of providing computational resources to the network, thereby supporting the task processing of RDs, as illustrated in Fig.~\ref{fig:main2}.
	It is further assumed that RDs establish a connection with the network only when they have an active task to execute and leave the system immediately after task completion.
	
	To demonstrate the practical application of the proposed algorithm, consider a university campus or urban area where IoT devices are deployed. These devices are divided into RDs and SDs. RDs, such as environmental sensors in laboratories or security cameras, generate tasks that need computational resources, while SDs provide these resources. The proposed algorithm efficiently assigns tasks to SDs, ensuring that the information from RDs is processed in a timely manner, before its value decays. For example, a temperature sensor in a laboratory provides data that is valuable only for a limited time. The algorithm’s VoI-based approach ensures that the most relevant tasks are assigned to available SDs, optimizing resource use in dynamic, real-time IoT networks like those found in university campuses or smart cities.
	The number of RDs present at a given time slot $t$, denoted as $I^{(t)}$, follows a Poisson distribution with an average value of $\lambda_{\text{In}}$. Similarly, the number of SDs at the same time slot, denoted as $J^{(t)}$, follows a Poisson distribution with an average value of $\lambda_{\text{Ser}}$\footnote{
		Although real-world IoT traffic may exhibit bursty or correlated behavior, Poisson distributions for task arrivals and resource availability are widely adopted in the literature due to their analytical tractability and ability to model memoryless processes \cite{mao2017survey, li2019resource, chen2019mobile}. This modeling choice enables the derivation of closed-form expressions and focuses our analysis on the fundamental aspects of computing availability and information value. Extensions to more general arrival models such as Markov-modulated Poisson processes or empirically fitted distributions are left for future work.}.
	The arrival time for SD $j$ is represented by $\tau_j$, where $0 \leq \tau_j \leq t$, and the arrival time for RD $i$ is denoted as $\tau_i$, where $0 \leq \tau_i \leq t$ as illustrated in Fig. \ref{fig:time-structure}. The set of RDs and SDs at time slot $t$ is represented by $\mathcal{I}^{(t)} = \{i\}^{I^{(t)}}_{1}$ and $\mathcal{J}^{(t)} = \{j\}^{J^{(t)}}_{1}$, respectively, and $t$ represents the current time slot. 
	To specify a period of time with duration \(\tau\), during which RDs and SDs have been present in the network, their collection, through the $\tau$ successive time slots,  is given by \(\bar{\mathcal{I}}^{(t)} = \bigcup^{t}_{t' = t-\tau} \mathcal{I}^{(t')}\) and \(\bar{\mathcal{J}}^{(t)} = \bigcup^{t}_{t' = t-\tau} \mathcal{J}^{(t')}\), respectively.
	A task duration of RD $i$ is denoted by ${Y}_i$, following an exponential distribution with a mean equal to $1/{\bar{\lambda}_{\text{In}}}$.
	Likewise, the time duration for SD $j$ that remains in the network, independent of task computing, is denoted by ${Q}_{j}$. This duration follows an exponential distribution with a mean of ${1}/{\bar{\lambda}_{\text{Ser}}}$.
	\begin{figure}
		\centering
		\includegraphics[width=1\linewidth]{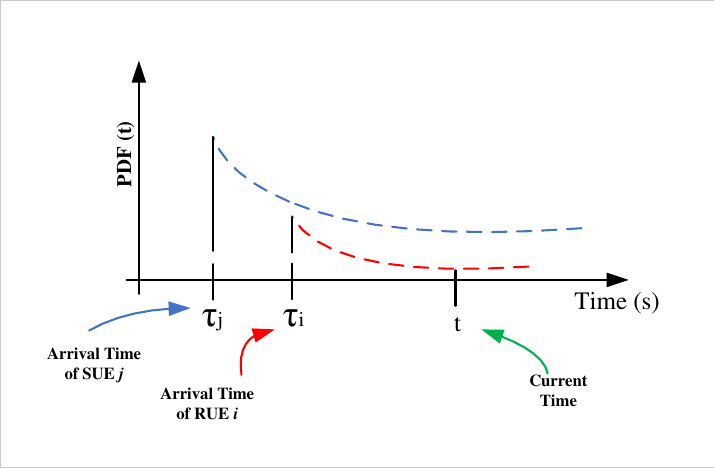}
		\caption{The framework of the arrival time  for the SDs and RDs.}
		\label{fig:time-structure}
	\end{figure}
	
	%--------------------------------------------------------
	The size of the task associated with RD $i$, denoted as 
	$w^{(t)}_{i}\sim \mathcal{N^{+}}\left(\mu_{\text{In}},\sigma^2_{\text{In}}\right) $, follows a
	positive normal distribution with mean $\mu_{\text{In}}$ and variance $\sigma^2_{\text{In}}$. 
	Similarly, the available computation capacity of SD $j$, denoted as $v^{(t)}_{j}\sim \mathcal{N^{+}}\left(\mu_{\text{Ser}}, \sigma^2_{\text{Ser}}\right)$,
	follows a positive normal distribution with mean $\mu_{\text{Ser}}$ and variance $\sigma^2_{\text{Ser}}$
	\footnote{
		Through this stochastic formulation, the variability in device performance, energy availability, and task load across IoT nodes is effectively captured, reflecting the intrinsic heterogeneity of real-world deployments
		\cite{li2012energy,li2013energy,page2005dynamic}
	}.
	In addition, we consider that a software-define network\footnote{
		In the proposed framework, the SDN functions solely as a lightweight controller and task assigner, without imposing significant computational burden. 
		For illustration, considering a mean arrival rate of requesting users $\lambda_{\mathrm{In}} = 1$ per time slot and assignment packets of size 512~bytes, the total communication overhead per update is approximately $512 \times \lambda_{\mathrm{In}}$~bytes, which is negligible and easily managed by current SDN infrastructures. 
		This overhead is minimal compared to the typical size of IoT tasks, and thus does not affect overall system performance. 
		Such lightweight assignment operations can be executed efficiently through the control and worker planes in Kubernetes~\cite{Traefik2025_K8sPlanes}.
	} (SDN) controller It is responsible for controlling the network and assigning RDs to the SDs, as represented in Fig. \ref{fig:main2}.
	To enhance the readability of the paper, the variables and symbol notations are listed in Table. \ref{symb}.
	\begin{table}[]
		\centering
		\caption{Main notations and parameters.}
		\label{symb}
		\begin{tabular}{|c|l|}
			\hline
			\rowcolor[HTML]{38FFF8}
			\textbf{Symbol}	& \textbf{Definition} \\ \hline
			\multirow{2}{*}{$\delta^{(t)}_{i,j}$}	& Binary variable that assigns task of \\ & RD $i$ to SD $j$   \\ \hline
			\multirow{2}{*}{$\alpha^{(t)}_{j}$	}&  Binary variable that determines the utilization \\& of the SD $j$   \\ \hline
			\multirow{2}{*}{	$w^{(t)}_{i}$/ $v^{(t)}_{i}$ } & Size of task RD $j$/ the available  \\& computing resources in SD $j$ \\ \hline
			$\tau_{i}$/ $\tau_{j}$	&  Interval time for RD $i$/ SD $j$ \\ \hline
			$\lambda_{\text{In}}$/	$\lambda_{\text{Ser}}$	& Mean of number of  RDs /SDs in time  \\ \hline
			\multirow{2}{*}{$\mu_{\text{Ser}}$/ $\sigma^{2}_{\text{Ser}}$}	&  Mean/ variance of the size of available
			\\ &
			computing resources in SDs \\ \hline
			$\mu_{\text{In}}$/ $\sigma^{2}_{\text{In}}$	&  Mean / variance of task size for RDs\\ \hline
			\multirow{2}{*}{$\bar{\lambda}_{\text{In}}$/$\bar{\lambda}_{\text{Ser}}$}&  Mean duration of presence of RDs/ SDs \\ &in the network\\ \hline
		\end{tabular}
	\end{table}
	To calculate the probability of not having any SDs in the network, we can multiply the probabilities of not having any SDs in each individual time slot. The probability for a duration of $\tau$  \textcolor{black}{successive} time slots \textcolor{black}{is} expressed in the following manner:
	\begin{align}
		&\Pr(|\bar{\mathcal{J}}^{(t)}|<1)=\prod^{t}_{t'=t-\tau} \Pr(|J^{(t')}|<1)
		\\
		&
		= (\exp{\left(- \lambda_{\text{Ser}}\right)})^{\tau}=\exp{\left(-\tau \lambda_{\text{Ser}}\right)}.
	\end{align}
	In other words, due to the i.i.d. property, the probability that no SD exists in the successive $\tau$ slots is equal to the probability that there are zero SDs in each time slot, raised to the power of $\tau$.
	\subsection{Optimization Variables:}
	To express the capability of assigning tasks to SD $j$, we introduce a binary variable $\alpha^{(t)}_j\in\left\{0,1\right\}$. Additionally, we define another binary variable $\delta^{(t)}_{i,j}\in\left\{0,1\right\}$ to indicate whether the task of RD $i$ is assigned to SD $j$ at time slot $t$.
	\subsection{Constraints}
	We impose several constraints to ensure the feasibility and effectiveness of the  scheme:
	\subsubsection{Task Assignment Constraints}
	In this paper, we consider a full offloading scenario where each RD is assigned to at most one SD~\footnote{Task offloading can be implemented in either a partial or full offloading manner~\cite{khalili2019joint,wang2020energy}. 
		In this paper, due to its application in IoT devices with simple hardware, we consider a full offloading scenario.
	}.
	To guarantee that each RD is assigned to at most one SD, we enforce the following constraint:
	\begin{align}
		\sum_{j} \delta^{(t)}_{i,j}\le 1,~~~~~ \forall i, \forall t.
	\end{align}
	\subsubsection{VoI Constraint}
	The  VoI quantifies the temporal relevance of a task’s data in an IoT network. It plays a critical role in determining the priority of tasks for assignment to  SDs, especially in dynamic and time-sensitive environments such as smart cities or industrial systems.	In this work, we define the VoI for a task generated by  RD  $i$ at time slot $t$ as $\kappa^{(t)}_i$. When the task first arrives at time $\tau_i$, its VoI is initialized to 1, i.e., $\kappa^{(\tau_i)}_i = 1$. If the task is not assigned to any SD, its VoI gradually decays over time, capturing the degradation in usefulness of outdated information. 
	We adopt an exponential VoI decay to model continuous information loss and ensure timely task assignment modeled as follows \cite{9751706}:
	\begin{align}
		\label{freshness1}
		\kappa^{(t)}_i =
		\begin{cases}
			\exp{\left( -\left( 1 - \sum_j \delta^{(t)}_{i,j} \right) \frac{(t - \tau_i)}{c_{\kappa}} \right)}, & t \geq \tau_i \\[4pt]
			1, & \text{otherwise.}
		\end{cases}
	\end{align}
	Here, $\delta^{(t)}_{i,j}$ is a binary indicator that equals 1 if the task of RD $i$ is assigned to SD $j$ at time $t$, and 0 otherwise. The parameter $c_{\kappa}$ controls the rate of VoI decay, which can vary depending on the nature of the task or application.
	To maintain task effectiveness, we enforce a constraint that requires the VoI of any task to remain above a predefined threshold $\kappa_{\text{th},i}$:
	\begin{align}
		\kappa^{(t)}_i \geq \kappa_{\text{th},i}, \quad \forall i, \forall t.
	\end{align}
	This constraint ensures that tasks are only processed if their information is still relevant at the corresponding time slot. For instance, in an industrial environment, sensors may report vibration levels from machines to detect potential failures. If such data is not processed within a few time slots, it may no longer reflect the current condition of the machinery and thus becomes less useful. 
	Similarly, in a smart city setting, a task reporting traffic congestion in a specific area is only effective if it is handled shortly after generation; otherwise, the traffic situation may have already changed. 
	Therefore, the VoI constraint allows the system to prioritize tasks that still carry meaningful and timely information, ensuring efficient use of computational resources and preserving decision-making accuracy in dynamic environments.
	A mathematical analysis of the parameters $c_{\kappa}$  and $\kappa_i$  in a queue model is given in the Appendix \hyperref[A4]{D}.
	\subsubsection{Presence Probability Constraints}
	The probability that SD $j$ leaves the network before RD $i$ must be below a predetermined threshold $\eta_{\text{Pres}}$. In other words, it must be ensured that the duration of presence of SD $j$ in the network for the following time intervals is greater than that of RD $i$, as follows:
	\begin{align}
		\label{pres}
		\eta_{\text{Pres}}\le\Pr\left({Q}_j\ge {Y_i} +\left(t-\tau_{j}\right) \Big{|} {Q}_j \ge   {\left(t-\tau_{j}\right)}  \right)\le 1, \forall i,j,
	\end{align}
	where $0\le \eta_{\text{Pres}}< 1$
	is the threshold for the probability of presence for SD $j$  in the future time slots. This constraint ensures that RDs are assigned tasks to SDs with a high probability of remaining available throughout the task execution, minimizing the risk of task interruptions and failures.
	Leveraging the memory-less property of the exponential distribution, constraint \eqref{pres} can be streamlined to $\Pr\left(Q_j \ge Y_i\right) \ge \eta_{\text{Pres}}$. Given the independence of $Y_i$ and $Q_j$, this can be expressed as:
	\begin{align}
		&\Pr({Q}_j\ge{Y}_i)=\int_{0}^{\infty}\int_{0}^{q}f_{Y,Q}(y,q)dydq,
		\\
		&=\int_{0}^{\infty} \bar{\lambda}_{\text{In}}e^{-\bar{\lambda}_{\text{In}}q}
		\int_{0}^{q}\bar{\lambda}_{\text{Ser}}e^{-\bar{\lambda}_{\text{Ser}}y} dydq
		=\frac{\bar{\lambda}_{\text{In}}}{\bar{\lambda}_{\text{In}}+\bar{\lambda}_{\text{Ser}}},
	\end{align}
	where $f_{Y,Q}(y,q)$ is the joint probability density function (PDF) of random variables $Y_i$ and $Q_j$. Since $\Pr\left({Q}_j\ge {Y}_i\right) \ge \eta_{\text{Pres}}$,
	we have the following constraint:
	\begin{align}
		\frac{\bar{\lambda}_{\text{In}}}{\bar{\lambda}_{\text{In}}+\bar{\lambda}_{\text{Ser}}}\ge \eta_{\text{Pres}}.
	\end{align}
	Consequently, satisfying constraint \eqref{pres} is feasible for the mean duration time for SDs and RDs, as expressed by
	${1}/{\bar{\lambda}_{\text{Ser}}}\ge({1}/{\bar{\lambda}_{\text{In}}})(\frac{\eta_{\text{Pres}}}{1-\eta_{\text{Pres}}})
	$\footnote{
		In practical scenarios, the duration of SD presence can significantly exceed the task duration of RDs. For instance, consider a laptop (as SD) with an average presence time  $({1}/{\bar{\lambda_{\text{Ser}}}})$ of 100 minutes and an IoT device (as RD) with an average task duration $({1}/{\bar{\lambda_{\text{In}}}})$ of a few seconds to a minute. In this case, the constraint can be satisfied with a high degree of certainty (99$\%$), ensuring that SDs remain available throughout RD task executions \cite{vu2019joint}.}.
	\subsubsection{Resource Availability Constraints}
	In order to guarantee that adequate resources are available to serve a RD once it is assigned to a SD, we introduce a constraint that restricts the probability of resource shortages. Considering the uncertainties in demand and resource availability, as well as the requirement to ensure a certain level of resource availability, we adopt the probabilistic method. The following constraint ensures that the probability of a shortage of computing resources for tasks is kept below $\eta_{\text{Ava}}$ as follows
	\begin{align}
		\Pr\left(v^{(t)}_{j}
		\le \sum_{i}\delta^{(t)}_{i,j} w^{(t)}_{i}\right)\le \eta_{\text{Ava}},~~~~ \forall j \in\mathcal{J}^{t}, \forall t,
		\label{ava1}
	\end{align}
	where $0\le\eta_{\text{Ava}}\le1$  is the maximum acceptable probability of computing resource scarcity.  Leveraging the \textcolor{black}{central limit theorem (CLT)}  and the properties of the normal distribution, 
	\textcolor{black}{we obtain 	the effective capacity in  Appendix \hyperref[A1]{A} for each server, denoted as $\mathfrak{C}_{\text{Effective}}(\eta_{\text{Ava}})$, as follows:}
	\begin{align}
		&
		%\hat{I}_{j}
		\sum_{i}\delta^{t}_{i,j}=\hat{I}_{j}
		\le
		\overbrace{
			\bigg(\frac{\mu_{\text{Ser}}+\sqrt{2}\sigma^2_{\text{Ser}}\text{erf}^{-1}\left(2\eta_{\text{Ava}}-1\right)}{\mu_{\text{In}}-\sqrt{2}\sigma^2_{\text{In}}\text{erf}^{-1}\left(2\eta_{\text{Ava}}-1\right)}
			\bigg)
		}^{\mathfrak{C}_{\text{Effective}}(\eta_{\text{Ava}})}, ~~~~\forall j,
		\label{ava2}
	\end{align}
	where \[\mathfrak{C}_{\text{Effective}}(\eta_{\text{Ava}})=\frac{\mu_{\text{Ser}}+\sqrt{2}\sigma^2_{\text{Ser}}\text{erf}^{-1}\left(2\eta_{\text{Ava}}-1\right)}{\mu_{\text{In}}-\sqrt{2}\sigma^2_{\text{In}}\text{erf}^{-1}\left(2\eta_{\text{Ava}}-1\right)}\]
	is considered as the effective  computing capacity of SDs.
	\subsection{Problem Formulation}
	In order to minimize the number of utilized SDs, we formulate an optimization problem based on the integer linear programming (ILP) model, incorporating effective capacity and assignment constraints.
	The problem can be precisely defined as follows:
	\begin{subequations}
		\label{main1}
		\begin{align}
			\min_{\boldsymbol{\alpha, \delta}} &\sum_{j} \alpha^{(t)}_{j}, ~~~~~~~~~~~~~~~~~~~~~ \forall t,
			\\
			\textbf{S.T:} & \sum_{j} \alpha^{(t)}_{j}\ge 1, ~~~~~~~~~~~~~~~~\forall t,
			\\
			&\sum_{i}{\delta}^{(t)}_{i,j}\le \mathfrak{C}_{\text{Effective}}(\eta_{\text{Ava}}),~~\forall j, \forall t,
			\label{ava1_in_prob}
			\\
			&
			\sum_{j}\delta^{(t)}_{i,j} = 1, ~~~~~~~~~~~~~~~~~\forall i, \forall t,
			\label{sum_d}
			\\&\kappa^{(t)}_{i}\ge\kappa_{\text{th},i}, ~~~~~~~~~~~~~~~~~~~~\forall i, \forall t,
			\label{value_ens}
			\\
			&
			\boldsymbol{\alpha, \delta} \in \{0,1\},
		\end{align}
	\end{subequations}
	where constraint \eqref{ava1_in_prob} represents a reformulation of constraint (\ref{ava1}) in a closed-form expression, which imposes a restriction on the maximum number of RDs assigned to each SD. Constraint \eqref{sum_d} ensures that each RD is assigned to only one SD. Lastly, constraint \eqref{value_ens} guarantees that the VoI associated with each RD exceeds a predefined threshold value $\kappa_{\text{th},i}$.
	
	\section{Proposed Solution}\label{solution}
	The problem formulated in \eqref{main1} belongs to the class of ILP problems, which are known to be NP-hard, and inherently challenging to solve. As a result, several approaches have been developed to tackle this problem, including Next-Fit (NF), Best-Fit (BF), and First-Fit (FF). These approaches draw inspiration from the bin packing problem. In scenarios where the bin sizes, represented by $\mathfrak{C}_{\text{Effective}}(\eta_{\text{Ava}})$, are uniform across all SDs, and the sizes of the objects are identical for all RDs, the FF, NF, and BF algorithms yield equivalent and optimal solutions (refer to Appendix  \hyperref[A2]{B}).
	Furthermore, there are two  strategies for managing waiting devices: FIFO and LIFO.
	We consider a dynamic IoT environment in which tasks (with VoI) are generated over time by  RDs, and  SDs  provide limited computing resources.
	To address the challenge of task computing assignment under uncertainty and resource constraints, we propose a scheduling and allocation method inspired by classical bin-packing techniques.
	Although a joint optimization of problem \eqref{main1} can theoretically provide the global optimum, its combinatorial complexity $\mathcal{O}\!\left(2^{I^{(t)}J^{(t)}}\right)$
	renders it impractical for real-time IoT systems. Therefore, we adopt a sequential structure in which tasks are first prioritized based on their instantaneous VoI and subsequently allocated using the effective capacity 
	$\mathfrak{C}_{\text{Eff}}(\eta_{\text{Ava}})$,	allowing a tractable yet performance-efficient solution.
	To have a better representation of process bin packing algorithm, with respect to the VoI of requested tasks, please see Algorithm \ref{Alg:main}.
	In this regard, this algorithm aims to efficiently assign tasks to bins (or servers) in each time slot. First, the considered tasks and server capacities are initialized, and new tasks and servers are introduced according to Poisson distributions.
	
	\subsection{Computational Complexity Analysis}
	The computational complexity of the proposed scheduling and allocation algorithm primarily depends on the task sorting and assignment procedures performed at each time slot \(t\). 
	At the beginning of every slot, newly arrived tasks and available SDs are initialized according to their stochastic arrival processes, after which the algorithm assigns tasks to SDs following the VoI-aware bin-packing principle.
	In the baseline (homogeneous) setting, where all SDs possess identical computational capacities and task sizes are normalized, the complexity is dominated by three main steps. 
	Firstly, the algorithm merges incoming tasks with those already waiting in the buffer, which incurs a linear cost of \(O(I^{(t)})\). 
	Secondly, tasks are sorted according to their priority or age when FIFO or LIFO scheduling is applied, resulting in a complexity of \(O(I^{(t)} \log I^{(t)})\). 
	Finally, each task is iteratively assigned to an available SD, which adds an additional \(O(I^{(t)} + J^{(t)})\) operations. 
	Consequently, the overall time complexity in the homogeneous scenario can be approximated as
	\begin{align}
		\mathcal{O}_{\text{hom}} = O(I^{(t)} \log I^{(t)}),
	\end{align}
	which demonstrates logarithmic scalability with respect to the number of tasks and ensures efficient operation in dense IoT networks.
	In contrast, under the heterogeneous condition—where task sizes and SD capacities follow random, non-normalized distributions—the assignment process becomes more involved. 
	Here, tasks must be sorted based on their computational demand, and for each task, the best-fitting SD is selected according to its remaining capacity. 
	This adaptive matching introduces an additional search component, leading to a worst-case complexity of
	\begin{align}
		\mathcal{O}_{\text{het}} = O(I^{(t)} \log I^{(t)} + I^{(t)} J^{(t)}).
	\end{align}
	Nevertheless, since the number of serving devices is typically much smaller than the number of requesting devices (\(J^{(t)} \ll I^{(t)}\)), the practical computational load remains close to \(O(I^{(t)} \log I^{(t)})\), which preserves the algorithm’s scalability and real-time feasibility.
	Moreover, in the extended version of the algorithm, the available SDs are also sorted based on their residual capacities before task assignment. 
	This additional step incurs a cost of \(O(J^{(t)} \log J^{(t)})\), slightly increasing the total complexity but substantially improving load balancing and bin utilization efficiency in heterogeneous environments. 
	Accordingly, the overall computational cost of the enhanced algorithm can be summarized as
	\begin{align}
		\mathcal{O}_{\text{total}} = O(I^{(t)} \log I^{(t)} + J^{(t)} \log J^{(t)} + I^{(t)} J^{(t)}),
	\end{align}
	which remains tractable and suitable for online implementation in practical IoT systems.
	Given an average task arrival rate of \( \lambda \) per second, the algorithm operates in an online fashion at each time slot, enabling it to process approximately \( \lambda \times 3600 \) task requests per hour. 
	This per-slot design eliminates the need for batch processing and allows efficient handling of high-frequency task arrivals in dense IoT deployments. 
	As a result, the algorithm maintains strong scalability characteristics and supports real-time task computation across large-scale networks such as industrial IoT and smart city systems\footnote{
		From a practical perspective, the distributed and event-driven nature of the proposed framework allows seamless integration into real-world IoT ecosystems characterized by dynamically varying task arrivals, network conditions, and computational resources. 
		In practical deployments such as {healthcare monitoring}, {intelligent transportation}, and {urban sensing systems}, heterogeneous devices continuously generate time-sensitive data streams in an asynchronous manner. 
		The proposed algorithm can be executed locally at edge nodes or lightweight fog servers without requiring centralized coordination, thereby ensuring scalable and resilient operation across a large number of distributed agents. 
		Moreover, since the computational complexity of the algorithm remains polynomial with respect to the number of participating entities, it is well-suited for real-time decision-making under highly dynamic and latency-critical conditions. 
		This property makes the framework particularly advantageous for {Edge AI}, where maintaining responsiveness and efficient resource utilization are crucial for operational reliability and service quality~\cite{wang2019edge,chavhan2022edge}.
	}
	\\
	The tasks are sorted according to FIFO or LIFO priority. For each task, the algorithm attempts to place it in the current bin without exceeding its capacity; if the bin is full, a new bin is used. If no bins are available, the VoI for the tasks decreases. The process ensures optimal task placement while dynamically managing capacity constraints and task priorities.
	It is worth noting that NF, FF, and BF are strategies for bin packing, however LIFO and FIFO are the ways in which RDs are prioritized for assigning.
	Moreover, the main source code of this paper is available in 
	\cite{56sp_yh16,nouruzi2024}.
	\begin{algorithm}
		\small
		\caption{VoI-Aware Bin Packing-Based Task Assignment}
		\label{Alg:main}
		\textbf{Initialization:} $\mathcal{I}^{(0)}=\phi$, $\kappa_{\text{th},i}=1, \forall i.$ 
		\\
		\For{each time slot $t$}{
			$I^{(t)}\sim Poiss(\lambda_{\text{In}})$
			,
			$\bar{\mathcal{I}}^{(t)}\leftarrow \bar{\mathcal{I}}^{(t-1)}\cup^{I^{(t)}}_{i}\{i\}$
			\\
			$J^{(t)}\sim Poiss(\lambda_{\text{Ser}})$
			\\
			$\boldsymbol{\delta}^{(t)}=\boldsymbol{0}$,
			$\boldsymbol{\alpha}^{(t)}=\boldsymbol{0}$
			\\
			Counter	$i=0$ 
			,
			Counter	$j=0$ 
			\\
			$*$ For applying FIFO, sort $\bar{\mathcal{I}}^{(t)}$ based on the priority of the  time first entry (At the border VoI)
			\\
			$**$ For applying LIFO, sort $\bar{\mathcal{I}}^{(t)}$ based on the priority of the time last entry (Biggest VoI)
			\\
			\While{$i\le |\bar{\mathcal{I}}^{(t)}|$}{
				\If{$\sum_{i}\delta^{(t)}_{i,j}\le \mathfrak{C}_{\text{Effective}}$}{
					Place task of RD $i$ in server/bin $j$
					\\
					$\delta^{(t)}_{i,j}=\delta^{(t)}_{i,j}+1$
					\\
					$\alpha^{(t)}_{i}=1$
					\\
					Continue to next RD
					\\
					$i\leftarrow i+1$
					\\
					\If{$i=|\bar{\mathcal{I}}^{(t)}|$}{
						$\bar{\mathcal{I}}^{(t)}= \phi$
						\\
						All tasks are addressed and there is no waiting RD
					}
				}
				\Else{
					\If{$j\le J^{(t)}$}{
						Utilize a new server/bin
						\\
						$j \leftarrow j+1$
					}
					\Else{
						The VoI decreases\\
						$\kappa^{(t)}_{i}\leftarrow\kappa^{(t)}_{i}\times\exp(-1)$
						\\
						$\bar{\mathcal{I}}^{(t)}\leftarrow \bar{\mathcal{I}}^{(t-1)}\cup(\cup^{I^{(t)}}_{i'\ne i}\{i'\})$
					}	
				}
			}
		}
	\end{algorithm}
	\section{Performance Evaluation and Simulation Results}\label{sim}
	To evaluate the effectiveness of the online probabilistic bin packing approach, we analyze and consider multiple scenarios to assess its performance.
	\subsection{Finding the Best Performance in the Worst Case Scenario}
	To ensure optimal performance of the online probabilistic bin packing approach in worst-case scenarios, our goal is to determine the maximum number of incoming RDs. This involves finding an upper bound, \textcolor{black}{which is a coefficient of the mean denoted as $c_{\text{upper}}\lambda_{\text{In}}$}, where $c_{\text{upper}}\ge 1$ and $c_{\text{upper}}\in\Bbb R^{+}$ represents a scaling factor. The value of this upper bound should satisfy the condition $\Pr\left(I\le c_{\text{upper}}\lambda_{\text{In}}\right)\ge \eta_{\text{upper}}$, where $0\le\eta_{\text{upper}}\le1$ denotes the minimum probability required for the random variable $I$ to be less than $c_{\text{upper}}\lambda_{\text{In}}$.
	To determine the value of $c_{\text{upper}}$, we utilize the inverse CDF of the random variable $I$, denoted as $F^{-1}_I(.)$. In this context, we have $\frac{F^{-1}_I(\eta_{\text{upper}})}{\lambda_{\text{In}}}\le c_{\text{upper}}$. This implies that, with a probability of at least $\eta_{\text{upper}}$, the number of incoming RDs will not exceed $c_{\text{upper}}\lambda_{\text{In}}$ in the worst-case scenario. This allows the algorithm to perform optimally by effectively allocating resources and filling every available bin. The number of used SDs (bins) is denoted as $\mathfrak{J}(\eta_{\text{upper}},\eta_{\text{Ava}})$, as defined below:
	\begin{align}
		\mathfrak{J}\left(\eta_{\text{upper}},\eta_{\text{Ava}}\right) =
		\frac{\frac{F^{-1}_{I}\left(\eta_{\text{upper}}\right)}{\lambda_{\text{In}}}\lambda_{\text{In}}}{\mathfrak{C}_{\text{Effective}}(\eta_{\text{Ava}}) }=\frac{F^{-1}_{I}\left(\eta_{\text{upper}}\right)}{\mathfrak{C}_{\text{Effective}}(\eta_{\text{Ava}})}.
	\end{align}
	When we assume that $\mathfrak{C}_{\text{Effective}}(\eta_{\text{Ava}})$ is uniformly distributed among all SDs, the worst performance is characterized by the utilization of $F^{-1}_{I}\left(\eta_{\text{upper}}\right)$ bins.
	\begin{figure}
		\centering	\includegraphics[width=1\linewidth]{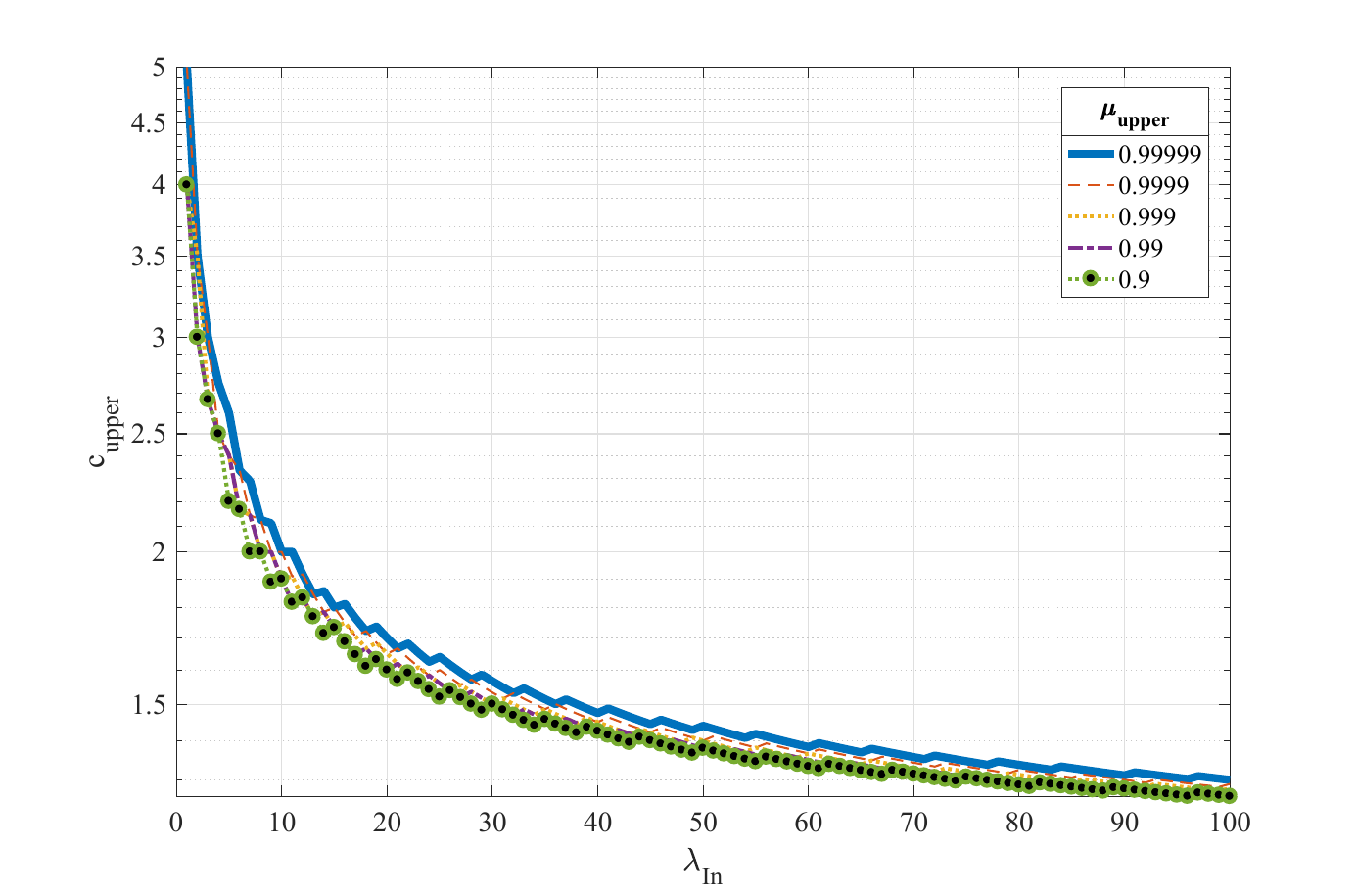}
		\caption{$c_{\text{upper}}$ versus $\lambda_{\text{In}}$.}
		\label{fig:upper}
	\end{figure}
	In  Fig. \ref{fig:upper}, we illustrate the values of $c_{\text{upper}}$ versus different value of $\lambda_{\text{In}}$.
	In  addition, to evaluate how sensitive \(c_{\text{upper}}\) is to changes in \(\lambda_{\text{In}}\), we can approximate the Poisson distribution using a normal distribution for large \(\lambda_{\text{In}}\) based on the central limit theorem:
	\[
	I \approx \mathcal{N}(\lambda_{\text{In}}, \lambda_{\text{In}}).
	\]
	Using this approximation, the inverse CDF becomes:
	\[
	F^{-1}_I(\eta_{\text{upper}}) \approx \lambda_{\text{In}} + z_{\eta_{\text{upper}}} \sqrt{\lambda_{\text{In}}},
	\]
	where \(z_{\eta_{\text{upper}}}\) is the \(\eta_{\text{upper}}\)-quantile of the standard normal distribution. Substituting this approximation into the expression for \(c_{\text{upper}}\), we obtain:
	\[
	c_{\text{upper}} \approx 1 + \frac{z_{\eta_{\text{upper}}}}{\sqrt{\lambda_{\text{In}}}}.
	\]
	Next, to quantify the sensitivity of \(c_{\text{upper}}\) with respect to \(\lambda_{\text{In}}\), we compute the derivative:
	\[
	\frac{\partial c_{\text{upper}}}{\partial \lambda_{\text{In}}} \approx -\frac{z_{\eta_{\text{upper}}}}{2 \lambda_{\text{In}}^{3/2}}.
	\]
	This result indicates that for large \(\lambda_{\text{In}}\), the sensitivity of \(c_{\text{upper}}\) to errors in \(\lambda_{\text{In}}\) is relatively small, with a scaling factor of \(\mathcal{O}(\lambda_{\text{In}}^{-3/2})\). For instance, if \(\lambda_{\text{In}} = 50\), a 10\% error in \(\lambda_{\text{In}}\) results in a minimal change in \(c_{\text{upper}}\), highlighting the robustness of the method in large-scale deployments. However, for smaller values of \(\lambda_{\text{In}}\), the sensitivity increases, and errors in estimating \(\lambda_{\text{In}}\) have a greater impact on performance.
	\\
	To address these scenarios, where \(\lambda_{\text{In}}\) might be small or fluctuate, we introduce the Chernoff bound, a distribution-free method that provides a conservative estimate for the tail of the Poisson distribution. The Chernoff bound is given by:
	\[
	\Pr\left(I \geq (1 + \delta) \lambda_{\text{In}}\right) \leq \exp\left(-\frac{\lambda_{\text{In}} \delta^2}{2 + \delta}\right),
	\]
	where \(\delta\) is a scaling factor. This bound allows us to compute \(c_{\text{ch}}\), a conservative estimate for the upper bound of task arrivals. To evaluate the sensitivity of \(c_{\text{ch}}\) to variations in \(\lambda_{\text{In}}\), we compute:
	\[
	\frac{\partial c_{\text{ch}}}{\partial \lambda_{\text{In}}} = \frac{h(c_{\text{ch}})}{\lambda_{\text{In}} h'(c_{\text{ch}})},
	\]
	where \(h(c) = \frac{(c-1)^2}{1+c}\) and \(h'(c)\) is the derivative of \(h(c)\). The sensitivity of \(c_{\text{ch}}\) to \(\lambda_{\text{In}}\) is small for moderate-to-large values of \(\lambda_{\text{In}}\), but becomes more significant for small values of \(\lambda_{\text{In}}\). In such cases, the Chernoff bound provides a more robust estimate of the upper bound, ensuring that the system remains stable and reliable even under parameter drift or estimation errors \cite{nelson2010stochastic,papoulis1965random}.
	\\
	Accordingly,  using the Gaussian approximation for large values of \(\lambda_{\text{In}}\) is suitable, where sensitivity to parameter estimation errors is low. For smaller or fluctuating \(\lambda_{\text{In}}\), the Chernoff bound offers a more conservative estimate, providing greater robustness to errors. By using both methods in tandem, the proposed framework ensures reliable performance in a wide range of IoT environments, regardless of the task arrival rate and its estimation errors.
	Furthermore, Fig.~\ref{fig:upper_bound_analysis} illustrates the sensitivity of \(c_{\text{upper}}\) with respect to \(\lambda_{\text{In}}\), confirming that the bound becomes increasingly stable as the arrival rate grows.
	\begin{figure}
		\centering
		\includegraphics[width=1\linewidth]{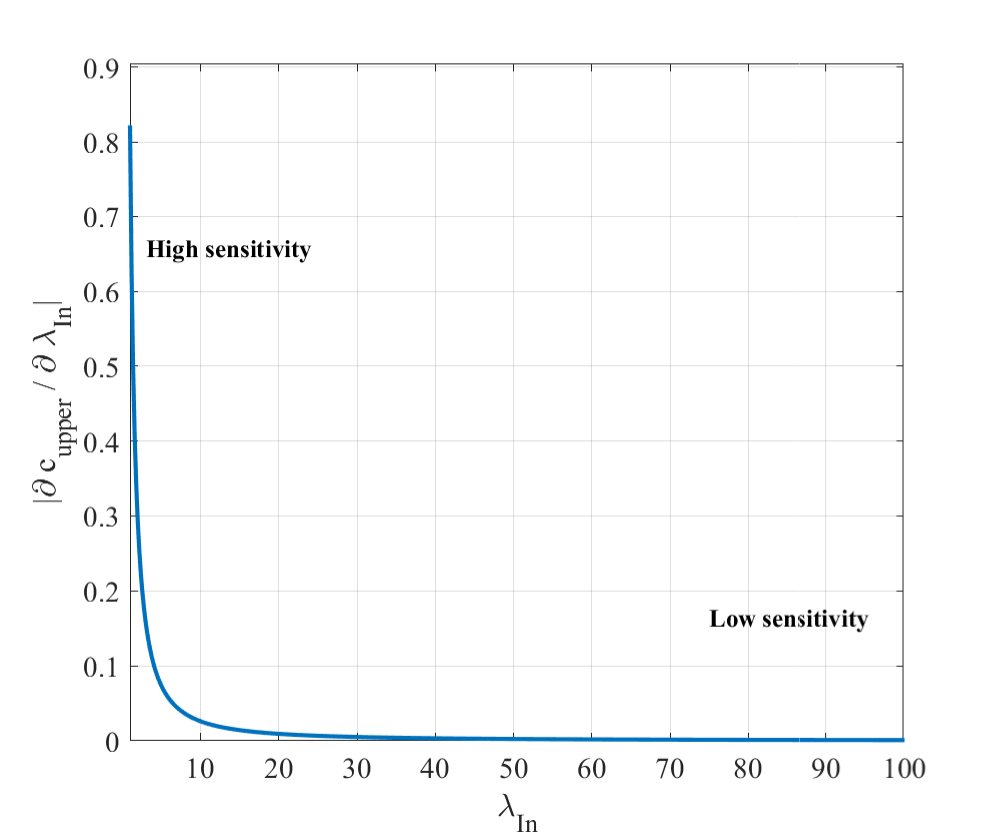}
		\caption{Sensitivity of \(c_{\text{upper}}\) to variations in \(\lambda_{\text{In}}\) using Gaussian approximation and Chernoff bound.}
		\label{fig:upper_bound_analysis}
	\end{figure}
	\subsection{Effect of RDs Statistics}
	In this section, we investigate the impact of RD statistics on the simulation results. It is important to note that, throughout this subsection, the statistics of SDs remain constant, with $\lambda_{\text{Ser}}$ set to 5 and $\mu_{\text{Ser}}$ set to 10.
	As shown in Fig. \ref{fig:effect-lamin}, an increase in $\lambda_{\text{In}}$ leads to a rise in the average number of used bins. However, this trend eventually saturates due to the absence of available bins. Furthermore, Fig. \ref{fig:voififolaminc} and Fig. \ref{fig:voilifolaminc} illustrate the impact of increasing $\lambda_{\text{In}}$ on the minimum VoI in the FIFO and LIFO scenarios, respectively. Additionally, Fig. \ref{fig:effect-lamintime} demonstrates that as $\lambda_{\text{In}}$ increases, the average waiting time also increases.

	\begin{figure}
		\centering
		\includegraphics[width=.9\linewidth]{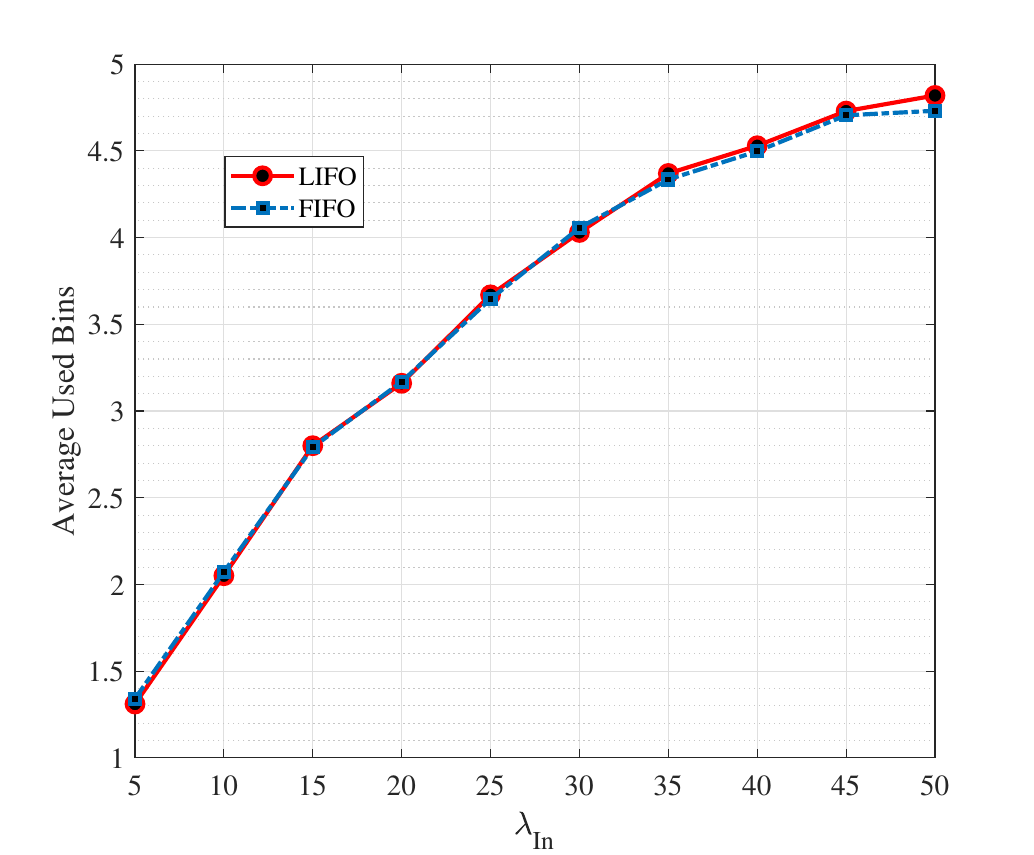}
		\caption{Evaluation of the effect of $\lambda_{\text{In}}$ on the average number of used bins $(\mu_{\text{In}}=1)$.}
		\label{fig:effect-lamin}
	\end{figure}

	\begin{figure}
		\centering
		\includegraphics[width=1\linewidth]{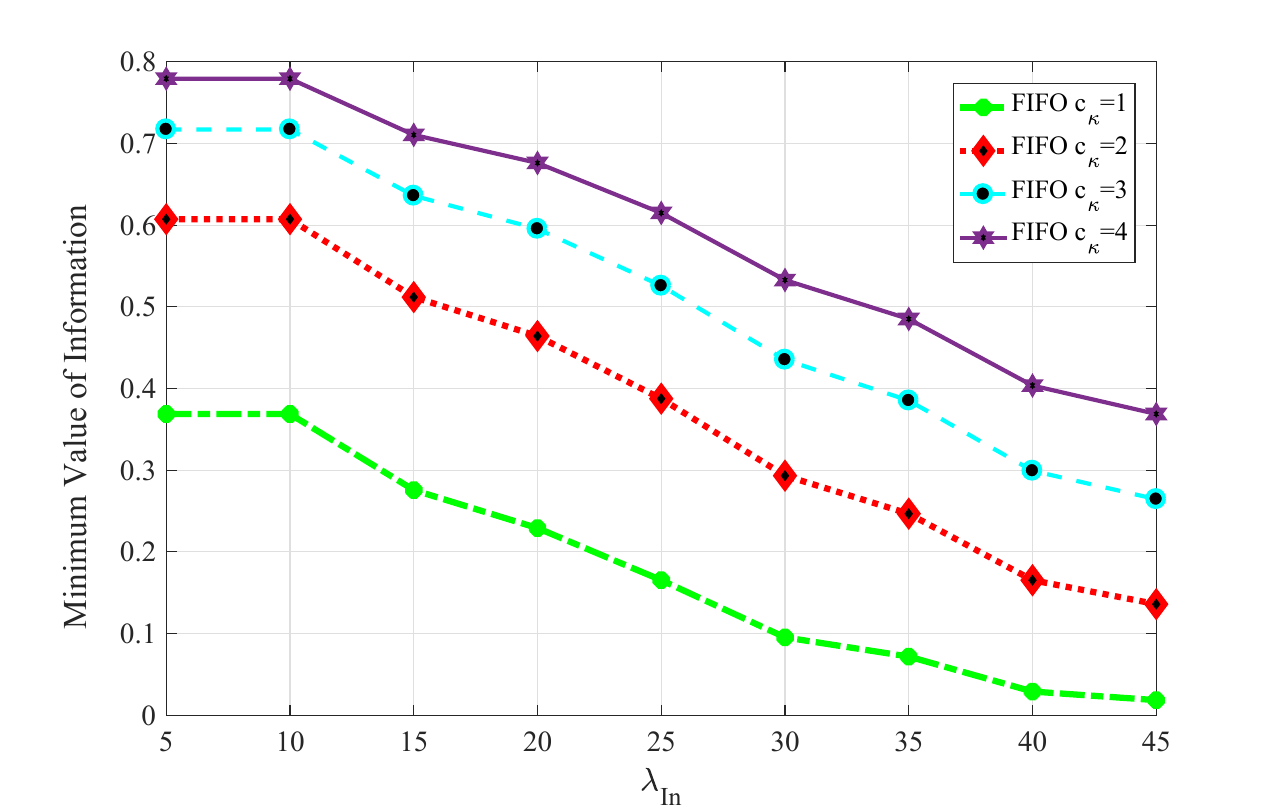}
		\caption{Effect of $\lambda_{\text{In}}$ on the VoI in the FIFO scenario.}
		\label{fig:voififolaminc}
	\end{figure}
	\begin{figure}
		\centering
		\includegraphics[width=1\linewidth]{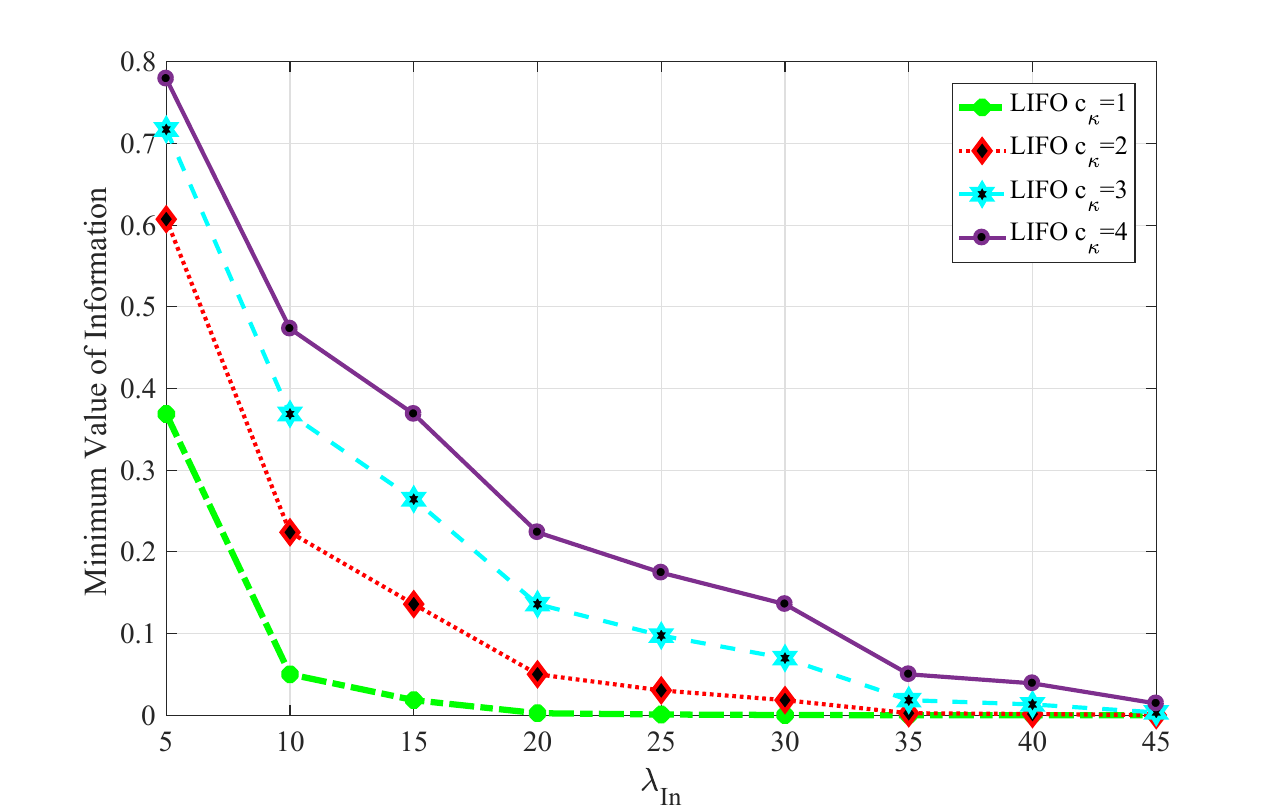}
		\caption{Effect of $\lambda_{\text{In}}$ on the VoI in the LIFO scenario.}
		\label{fig:voilifolaminc}
	\end{figure}

	\begin{figure}
		\centering
		\includegraphics[width=.9\linewidth]{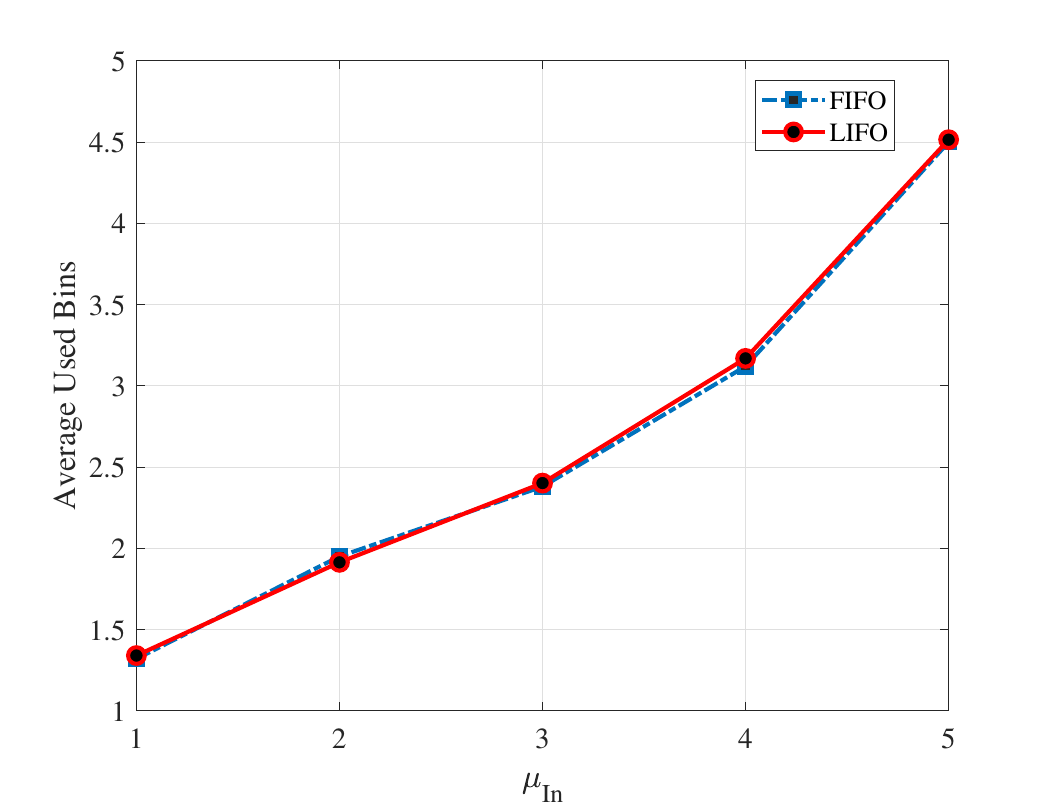}
		\caption{Evaluation of effect of $\mu_{\text{In}}$ on the average number of used bins  $(\lambda_{\text{In}}=5)$.}
		\label{fig:muin}
	\end{figure}

	\begin{figure}
		\centering
		\includegraphics[width=1.1\linewidth]{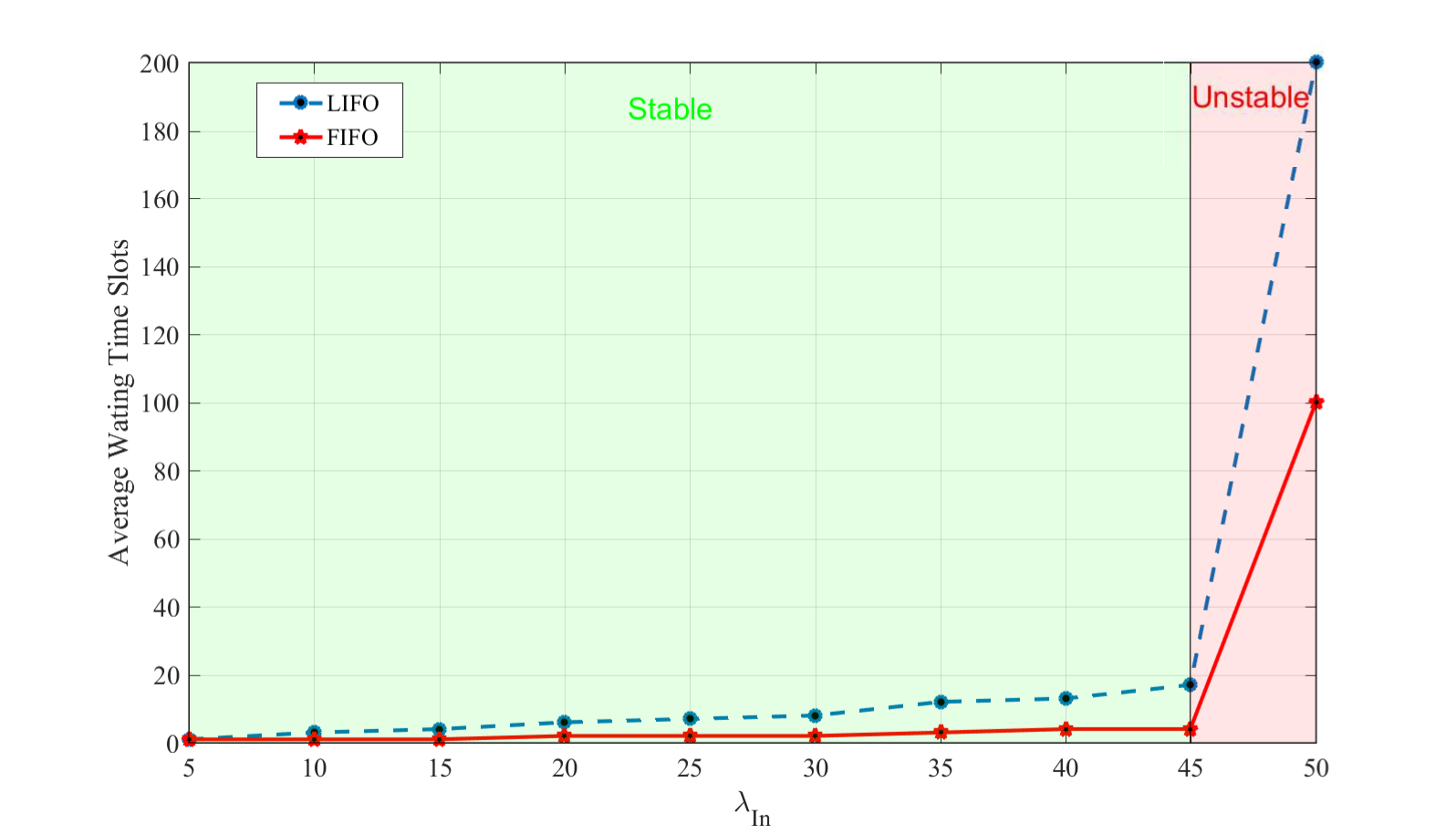}
		\caption{Average waiting time in FIFO and LIFO scenarios affected by $\lambda_{\text{In}}$.}
		\label{fig:effect-lamintime}
	\end{figure}
	%%%%%%%%%%%%%%%%%%%%%%%%%%%%%%%%%%%%%%%%%%
	The impact of $\mu_{\text{In}}$ on the average number of used bins is depicted in Fig. \ref{fig:muin}. Additionally, Fig. \ref{fig:voififomuinc} and Fig. \ref{fig:voilifomuinc} illustrate the influence of $\mu_{\text{In}}$ on the VoI in the FIFO and LIFO scenarios, respectively. Furthermore, Fig. \ref{fig:muintime} reveals that as $\mu_{\text{In}}$ increases, the average waiting time also increases.
	\begin{figure}
		\centering
		\includegraphics[width=1.1\linewidth]{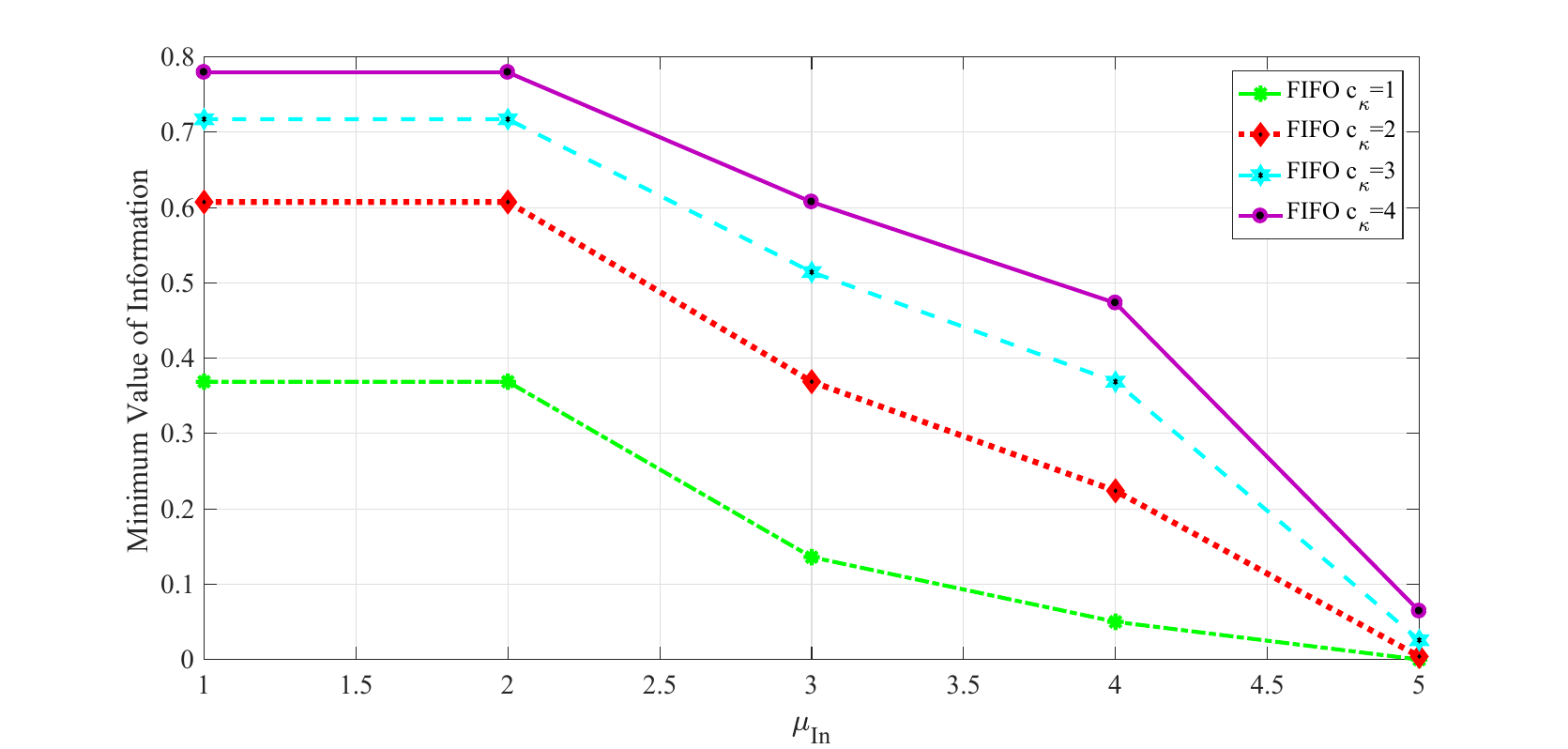}
		\caption{Effect of $\mu_{\text{In}}$ on the VoI in the FIFO scenario.}
		\label{fig:voififomuinc}
	\end{figure}
	\begin{figure}
		\centering
		\includegraphics[width=1\linewidth]{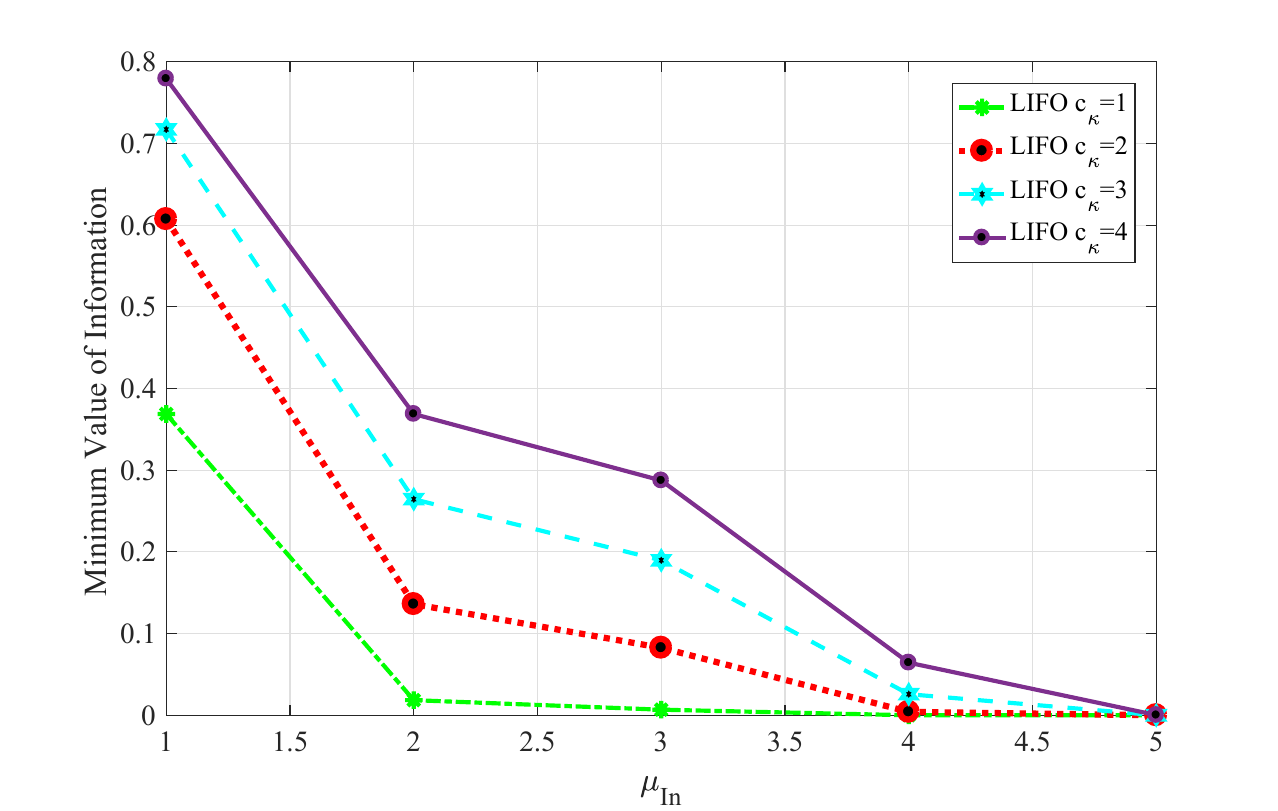}
		\caption{Effect of $\mu_{\text{In}}$ on the VoI in the LIFO scenario.}
		\label{fig:voilifomuinc}
	\end{figure}
	\begin{figure}
		\centering
		\includegraphics[width=1\linewidth]{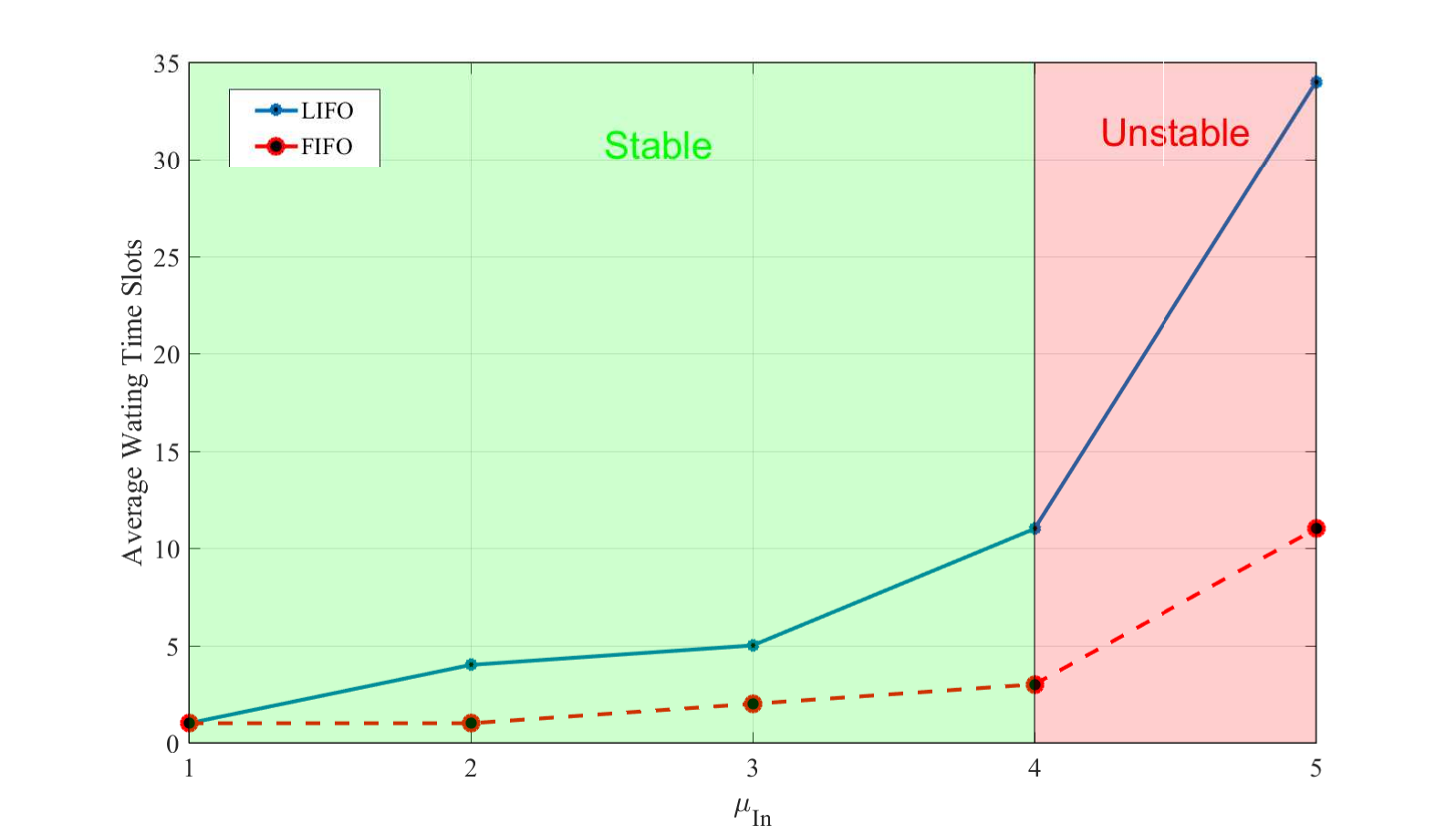}
		\caption{Average waiting time in FIFO and LIFO scenarios affected by $\mu_{\text{In}}$.}
		\label{fig:muintime}
	\end{figure}
	%In addition, Fig. \ref{fig:effect-mu} illustrates the impact of $\mu_{\text{In}}$ on the utilization of SDs. As $\mu_{\text{In}}$ increases, the number of utilized SDs also increases. Notably, a comparison between Fig. \ref{fig:lambda-in} and Fig. \ref{fig:effect-mu} reveals that an increase in $\mu_{\text{In}}$ leads to a higher utilization of SDs.
	%\begin{figure}
	%	\centering
	%	\includegraphics[width=1\linewidth]{"../fig/lambda In"}
	%	\caption{Effect of $\lambda_{\text{In}}$ on the number of used SDs}
	%	\label{fig:lambda-in}
	%\end{figure}
	%\begin{figure}
	%	\centering
	%	\includegraphics[width=1\linewidth]{"../fig/effect mu"}
	%	\caption{Effect of $\mu_{\text{In}}$ on the number of used SDs.}
	%	\label{fig:effect-mu}
	%\end{figure}
	\subsection{Effect of $\eta_{\text{Ava}}$}
	To assess the impact of $\eta_{\text{Ava}}$ on the average number of used bins, we examine Fig. \ref{fig:muava}. Notably, increasing $\eta_{\text{Ava}}$ leads to a decrease in the average number of bins used. This trend arises from the nature of the inverse error function, $\text{erf}^{-1}(.)$, which is a decreasing function. When $0<\eta_{\text{Ava}}<0.5$, then it follows that $\text{erf}^{-1}(2\eta_{\text{Ava}}-1)\geq 0$. In this case, both the numerator and denominator of equation \eqref{ava2} decrease. However, it is important to note that the decrease in the denominator actually increases the value of the effective capacity $\mathfrak{C}_{\text{Effective}}$.
	As a result, by increasing the capacity of each bin, the average number of used bins decreases. 
	In addition, to show that by increasing $\eta_{\text{Ava}}$, the effective capacity increases, the numerical results for the effect of $\eta_{\text{Ava}}$ are visually illustrated in Fig. \ref{fig:effect-etaava-theory}.
	\begin{figure}
		\centering
		\includegraphics[width=1\linewidth]{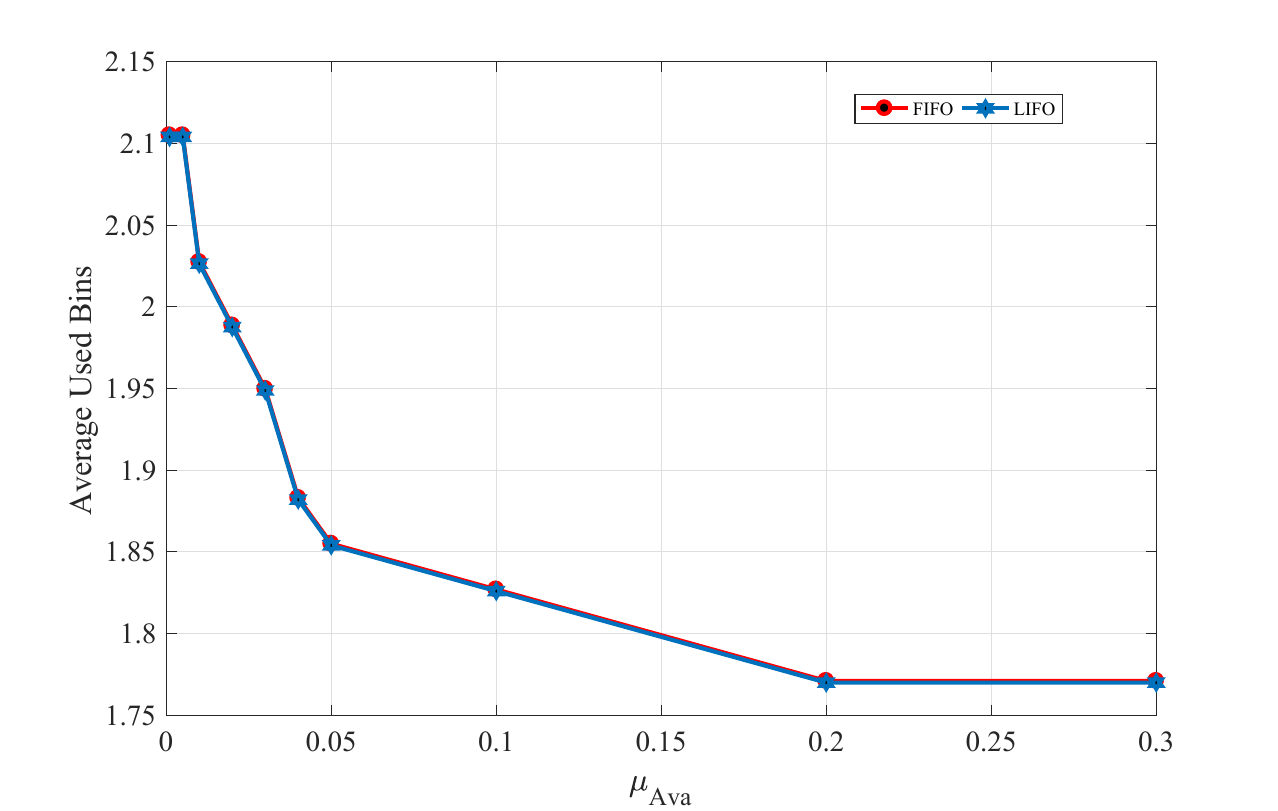}
		\caption{Evaluation of effect of $\eta_{\text{Ava}}$ on the average number of used bins.}
		\label{fig:muava}
	\end{figure}
	\begin{figure}
		\centering
		\includegraphics[width=1\linewidth]{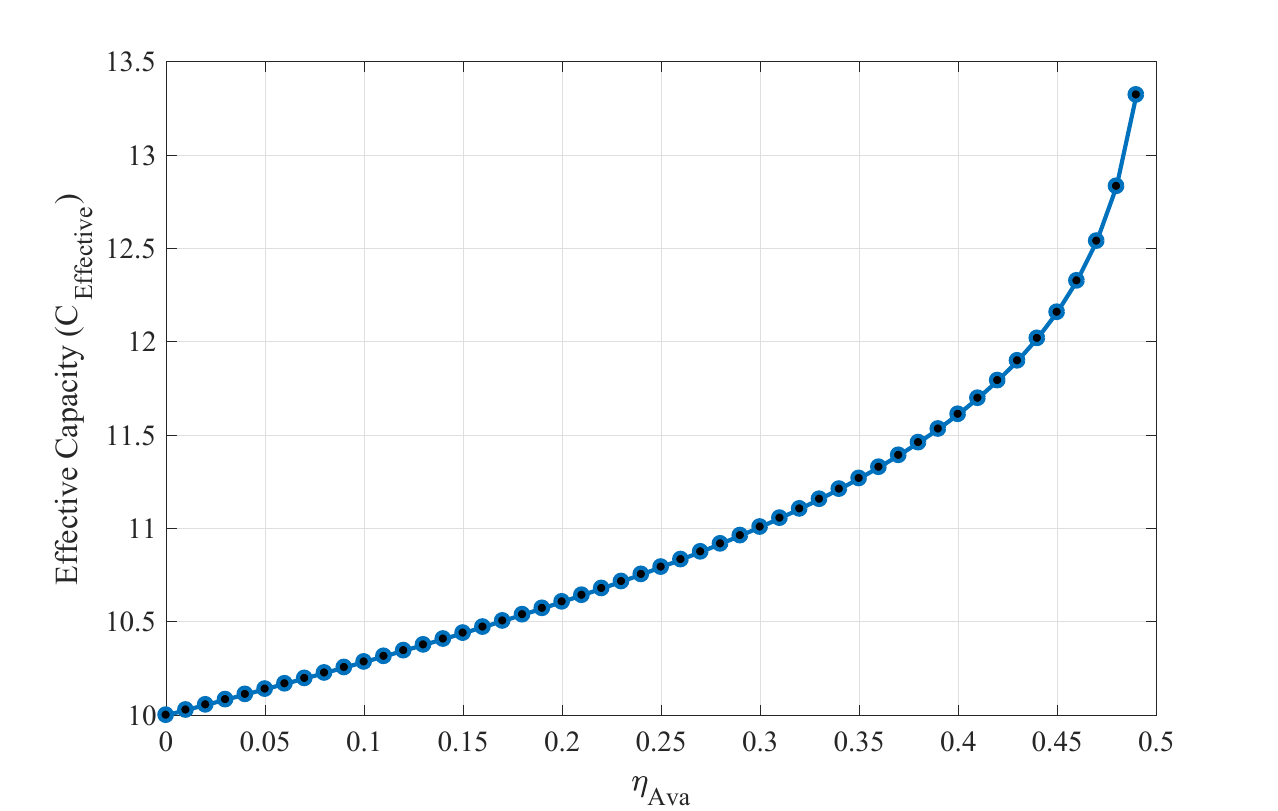}
		\caption{Effect of $\eta_{\text{Ava}}$ on the effective capacity $\mathfrak{C}_{\text{Effective}}$.}
		\label{fig:effect-etaava-theory}
	\end{figure}
	\section{Feasibility Analysis}
	The feasibility of solving the optimization problem is evaluated by analyzing its tractability under different queuing scenarios, providing a foundation for simulation or implementation.  
	In the first scenario, we consider a single queue with infinite capacity, where tasks arriving from the RD are stored without any risk of being dropped due to buffer limitations. This allows for a performance analysis of the system without queuing constraints.  
	In the second scenario, each SD \( j \) maintains its own queue with a finite buffer of length \( \mathfrak{L}_j \). This setup more accurately reflects real-world system constraints, making it essential to assess task scheduling and resource allocation strategies under these conditions.
	\subsection{Unique Central  Buffer Analysis}
	Constraint \eqref{value_ens} plays a critical role in determining the feasibility of problem \eqref{main1}. Specifically, it sets a maximum waiting time for RD $i$, during which its information remains valuable, as $c_{\kappa}\ln(1/\kappa_{\text{th}})$ time units after $\tau_{i}$ (refer to    Appendix \hyperref[A3]{C}). When employing the FIFO strategy, problem \eqref{main1} is feasible if the following condition is satisfied:
	\begin{align}
		\frac{F^{-1}_{I}(\eta_{\text{upper}})}{\tau\mathfrak{C}_{\text{Effective}}}\le c_{\kappa}\ln(1/\kappa_{\text{th}}).
	\end{align}
	On the other hand, if the LIFO strategy is chosen, the probability that the problem \eqref{main1} is not feasible is less than $\eta_{\text{Ex-Ser}}$, if we have:
	\begin{align}
		&\prod^{\lfloor c_{\kappa}\ln(1/\kappa_{\text{th}})\rfloor}_{t'=1}
		\Pr\left(|J^{(t')}|\le \frac{F^{-1}_{I}(\eta_{\text{upper}})}{\mathfrak{C}_{\text{Effective}}}\right)\le \eta_{\text{Ex-Ser}},
		\\
		&\left(F^{-1}_{J}\left(\eta_{\text{Ex-Ser}}\right)\right)^{\lfloor(c_{\kappa}\ln(1/\kappa_{\text{th}}))\rfloor}
		\le\left(\frac{F^{-1}_{I}(\eta{\text{upper}})}{\mathfrak{C}_{\text{Effective}}}\right).
	\end{align}

	\subsection{Existence of Individual Buffer  Analysis}
	In this scenario, we consider a buffer for queening arrival requests for SD $j$ with capacity \( \mathfrak{L}_j \).  
	In this work, RDs dynamically join the network with computational tasks, which must be assigned to available servers before their information value decays. Each SD has limited capacity and a finite buffer, while the number of active SDs varies over time. Additionally, the duration a task remains on a server and the availability of SDs both follow exponential distributions.
	To model this scenario, we adopt the 
	\textit{G/M/J/L} queuing system, as \textit{G} represents the general arrival process of RDs, which may not strictly follow a Poisson distribution. \textit{M} denotes the exponentially distributed service duration, ensuring analytical tractability. \textit{J} \footnote{Because the number of servers varies over time, it is $J^{(t)}$.} captures the variable but constrained number of SDs. \textit{L} reflects the finite buffer size available for each SD. This model effectively characterizes our system’s constraints and operational dynamics, making it a more suitable choice than the standard \textit{M/M/J/L} model, which assumes Poisson arrivals.
	In this context, we analyze some criteria for such a system. 
	\subsubsection{Calculation of Probability of Blockage}
	Blocking occurs when active nodes are at their maximum capacity and their queue buffers are full.
	Observing that the mean arrival rate of RDs is $\lambda_{\text{In}}$ and the mean service rate of SDs is 
	$\lambda_{\text{Ser}}$, and considering that the number of servers varies over time, the probability of blockage can be expressed as follows:
	\begin{align}
		P_{\text{block}} = \sum^{\infty}_{j=0} P_{\text{block}|j=J},
		\label{block1}
	\end{align}
	where 
	$P_{\text{block}|j=J}$
	is the probability of blockage in the condition that we have exact $J$ SDs.
	In this regard, based on \textit{Erlang-B formula}  \cite{trivedi2001probability} (Page 517),
	by considering 
	$L=\mathfrak{L}_j$ for each SD,
	$P_{\text{block}|j=J}$
	is obtained by:
	\begin{align}  
		P_{\text{block}|j=J} = \frac{\frac{(\lambda_{\text{In}}/\mathfrak{C}_{\text{Effective}})^j}{j!}}{\sum^{J+L}_{i=0}\frac{(\lambda_{\text{In}}/\mathfrak{C}_{\text{Effective}})^i}{i!}},
		\label{block2}
	\end{align}
	where we  consider the service rate of each SD equal to its effective capacity $(\mathfrak{C}_{\text{Effective}})$.
	Finally, according to \eqref{block1} and \eqref{block2} and regarding the that $J\sim Poisson(\lambda_{\text{Ser}})$ we have:
	\begin{align}  
		P_{\text{block}} = \sum^{\infty}_{j=0}
		\frac{(\lambda_{\text{Ser}})^{j}\exp{(-j)}}{j!}
		\frac{\frac{(\lambda_{\text{In}}/\mathfrak{C}_{\text{Effective}})^j}{j!}}{\sum^{J+L}_{i=0}\frac{(\lambda_{\text{In}}/\mathfrak{C}_{\text{Effective}})^i}{i!}}.
		\label{block3}
	\end{align}
	\subsubsection{Calculating the Mean of Waiting Time and Worst-Case VoI}
	Based on \eqref{block3} the probability for availability of SDs is $(1-P_{\text{block}})$. Accordingly, the  effective RDs arrival rate is:
	\begin{align}
		\lambda_{\text{In}, \text{Effective}} = (1-P_{\text{block}})\lambda_{\text{In}}.
	\end{align}
	In this regard, the mean of waiting time is obtained by  \cite{trivedi2001probability} (Page 592):
	\begin{align}
		T_{\text{Mean Wait}}= \frac{\frac{P_{\text{block}}}{1-P_{\text{block}}}}{J\mathfrak{C}_{\text{Effective}}-\lambda_{\text{In}, \text{Effective}}}.
	\end{align}
	Accordingly, the worst-case for VoI occur when $P_{\text{block}} \rightarrow 1.$
	\\
	Consequently,  the effect of parameter on the performance of network. Fig. \ref{fig:effect-lamda-in} reveals that by increasing $\lambda_{\text{In}}$ the probability of blockage increases.
	\begin{figure}
		\centering
		\includegraphics[width=9.4cm, height=6cm]{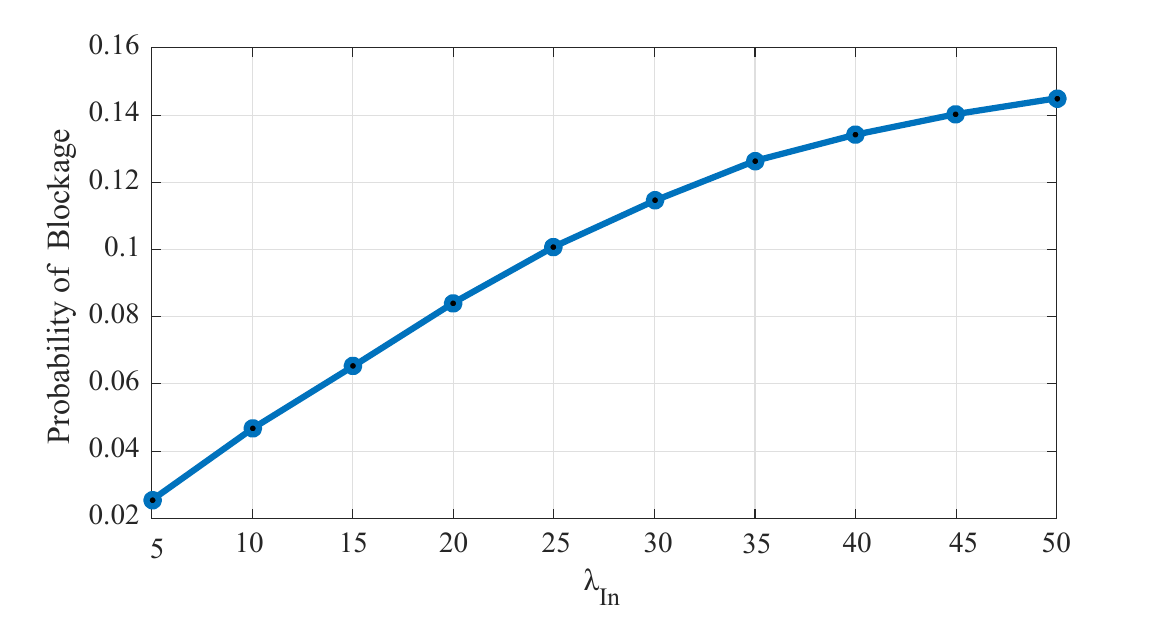}
		\caption{Effect of $\lambda_{\text{In}}$ on the probability of blockage $(P_{\text{block}})$.}
		\label{fig:effect-lamda-in}
	\end{figure}
	Conversely,  
	as demonstrated in Fig. \ref{fig:effect-lamda-ser}
	increasing 
	$\lambda_{\text{Ser}}$, reduces the probability of blockage.
	\begin{figure}
		\centering
		\includegraphics[width=9.4cm, height=6cm]{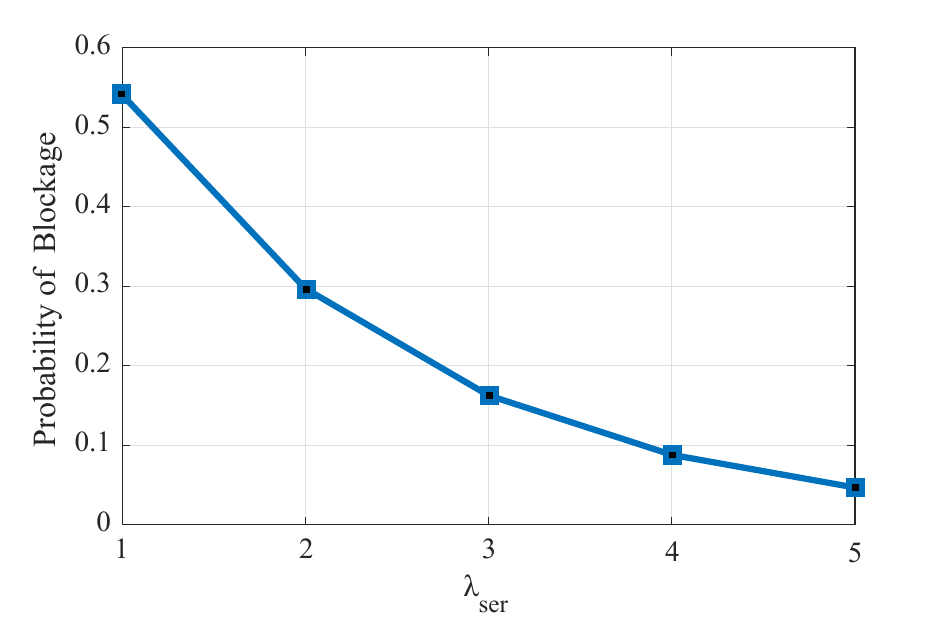}
		\caption{Effect of $\lambda_{\text{Ser}}$ on the probability of blockage $(P_{\text{block}})$.}
		\label{fig:effect-lamda-ser}
	\end{figure}
	Furthermore, the effect of length of buffer for each SD on probability of blockage is represented in Fig. \ref{fig:effect-l}.
	As a result, by increasing the length of buffer of each SD, the probability of blockage decrease. In other words,
	increasing the buffer capacity enables the system to accommodate a greater volume of requests until the servers are available, thereby reducing the likelihood of blocking.

	\begin{figure}
		\centering
		\includegraphics[width=9.8cm, height=7cm]{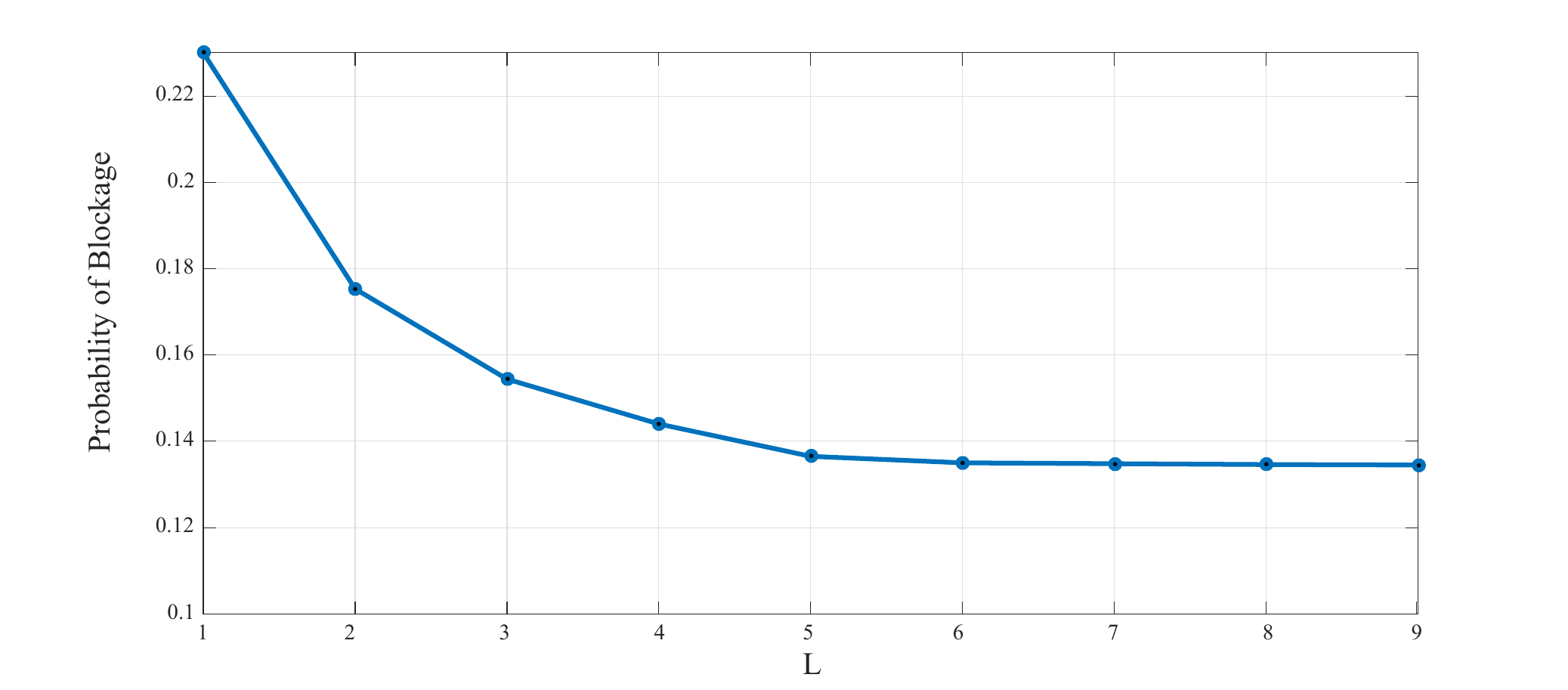}
		\caption{Effect of $L$ on the probability of blockage $(P_{\text{block}})$.}
		\label{fig:effect-l}
	\end{figure}
	\subsubsection{Performance Evaluation of Considering Limited Buffering}
	In this subsection, we evaluate the performance for a network whose SD buffers are discrete and of limited length.
	For simulation, we set parameters 
	$\lambda_{\text{In}}= 50$
	,
	$\lambda_{\text{Ser}}= 10$
	,
	$L =  5$
	and number of time slots is set $T=50$.
	Moreover, the VoI decay factor ($c_{\kappa}$)
	is set to $0.05$.
	In this regard, we consider two scenarios for addressing the tasks of RDs in the network.
	Accordingly, in \textit{Scenario 1}, aiming to  the preserving VoI, the arrival tasks are assigned to the first SD with  the least number of tasks in its buffer.
	In addition, in Scenario 2, the arrival tasks are assigned to the last bin that has an empty buffer, in order to minimize bin utilization.
	Consequently, the number of utilized bins in each time slot regarding these scenarios is represented in Fig. \ref{fig:bins}.
	Accordingly, by applying \textit{Scenario 2}, we can use less in the number of bins.
	\begin{figure}
		\centering
		\includegraphics[width=9cm,height=6cm]{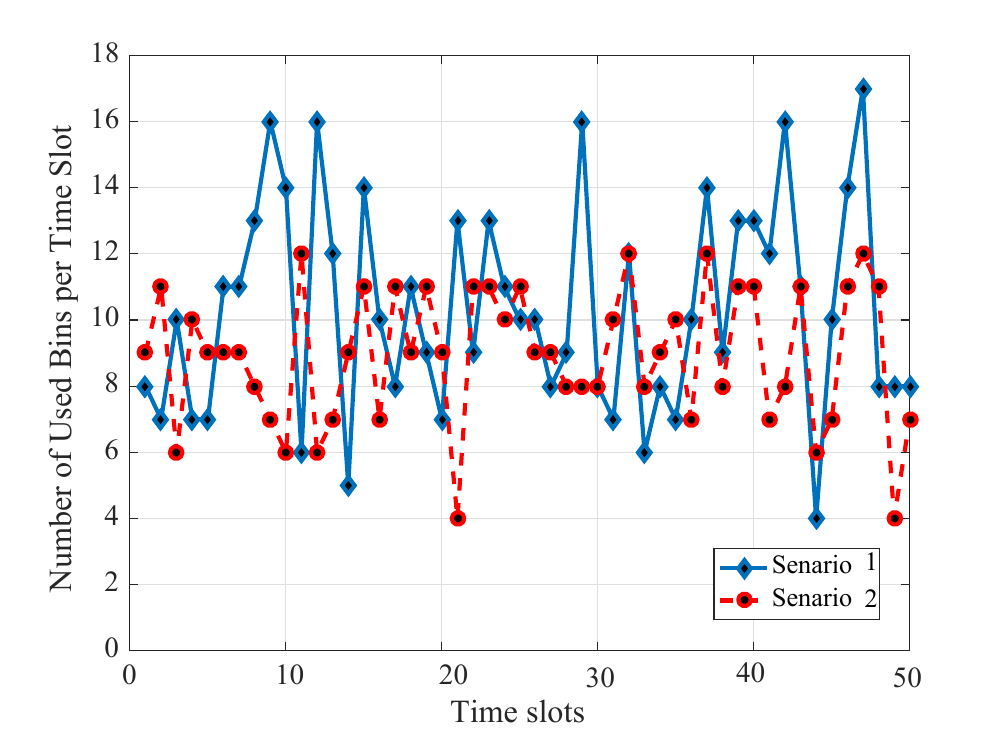}
		\caption{Number of used bins per time slot levering \textit{Scenario 1} and \textit{Scenario 2}.}
		\label{fig:bins}
	\end{figure}
	Finally, in Fig. \ref{fig:voi} we illustrate the average VoI in the time  by applying two scenarios for addressing tasks. As a result, by applying \textit{Scenario 1}, VoI  is better preserved compared to \textit{Scenario 2}  because tasks are placed in free buffers.
	\begin{figure}
		\centering
		\includegraphics[width=9cm,height=6cm]{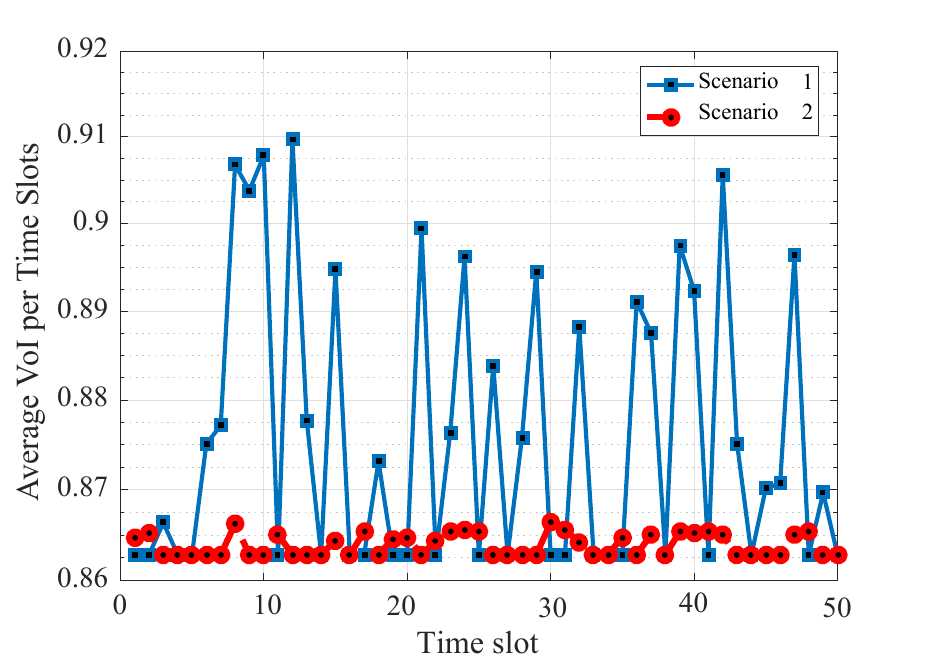}
		\caption{The average of VoI in each time slot.}
		\label{fig:voi}
	\end{figure}
	\subsection{Extension to Heterogeneous Scenarios:}  
	A new heterogeneous simulation scenario has been incorporated to complement the computational complexity analysis and validate the framework under practical non-uniform conditions. 
	The simulations are conducted over 1000 Monte Carlo iterations to ensure statistical robustness, with an average server capacity of $\mu_{\text{Ser}} = 10$. 
	Accordingly, we compare the heterogeneous scenario with the homogeneous scenario, in which the effective capacity of servers is represented by a single normalized value derived from the closed-form expressions. 
	In contrast, in the heterogeneous scenario, both task sizes and server capacities follow distinct random distributions, making closed-form normalization inapplicable.  
	As shown in Figure~\ref{fig:heterogeneous_comparison}, the heterogeneous method achieves the best performance under the {BF} strategy, consuming an average of 1.2 fewer bins compared to the homogeneous BF case. 
	This improvement arises because, without the closed-form restriction, the heterogeneous BF setup can better identify and allocate bins with diverse capacities. 
	Furthermore, the figure illustrates that as the task arrival rate ($\lambda_{\text{In}}$) increases, the performance gap between heterogeneous and homogeneous configurations widens, confirming the adaptability of the proposed algorithm to varying load intensities.  
	However, this benefit comes with a modest increase in sorting complexity due to residual capacity sorting in heterogeneous conditions. 
	The overall computational complexity of the extended scenario is 
	$\mathcal{O}(I^{(t)} \log I^{(t)} + J^{(t)} \log J^{(t)} + I^{(t)} J^{(t)})$,
	which remains tractable for real-time large-scale IoT systems. 
	
	\begin{figure}
		\centering
		\includegraphics[width=1.1\linewidth]{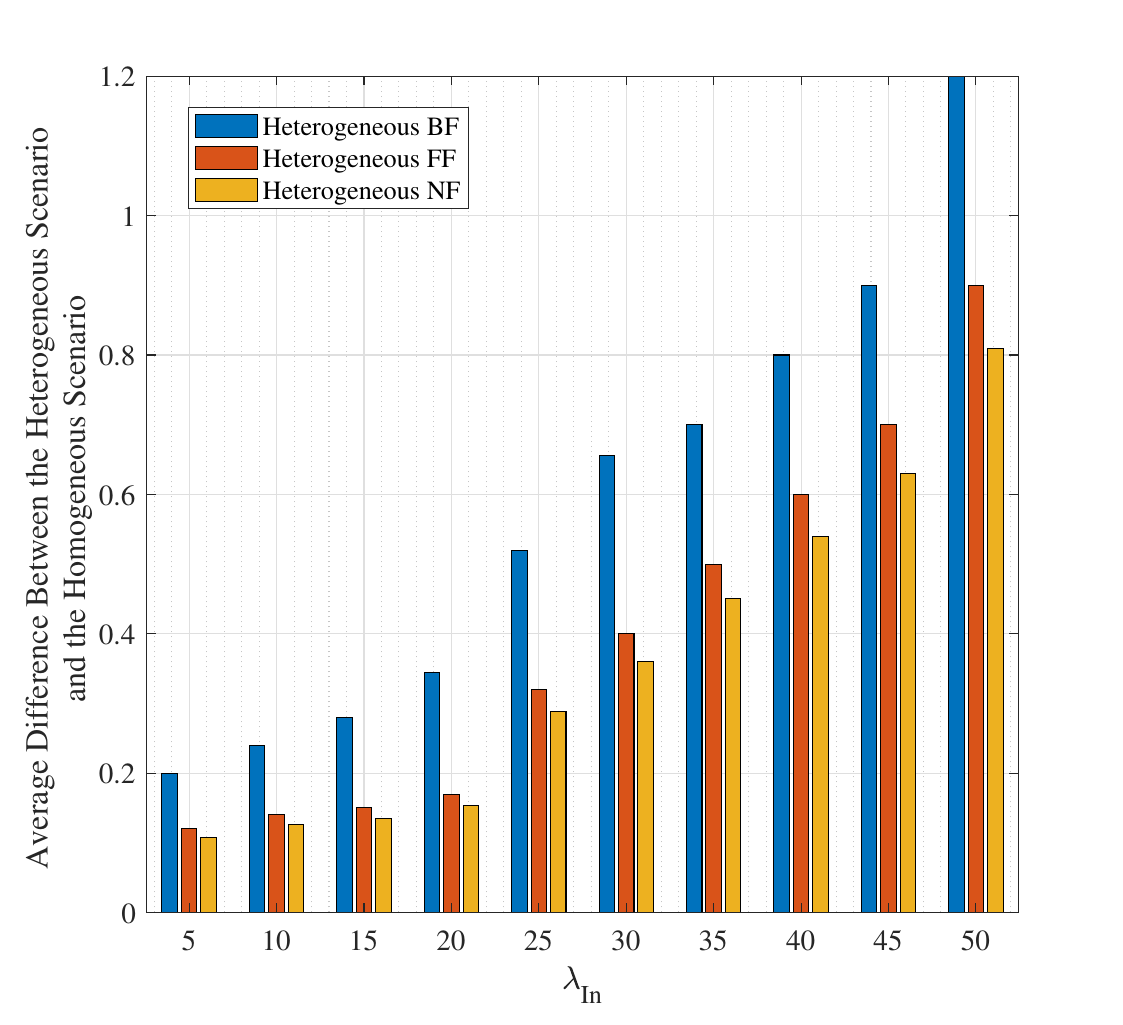}
		\caption{
			Average difference between the number of bins used in the homogeneous BF, FF, NF scenario, compared to the performance of the proposed homogeneous scenario. $(\mu_{\text{In}}=1).$
		}
		\label{fig:heterogeneous_comparison}
	\end{figure}
	
	\section{Technical and Practical Aspects and Prospective}
	In this section, we evaluate the technical and practical aspects of applying the proposed framework, based on the \textit{3rd Generation Partnership Project} (3GPP) and the container orchestration system, \textit{Kubernetes}.
	According to \cite{3gpp_edge_computing}, 3GPP outlines the architecture of edge computing, stating that an edge system can include anything from end-user devices (e.g., sensors, smartphones, etc.) to the local data center of the service provider. These systems may have servers installed on customer premises or in data centers.
	Furthermore, \textit{5G Americas}, in \cite{5g_americas_dcc}, evaluates the requirements of different types of edge zones, including device edges. Additionally, \textit{5G Americas} proposes distributed and resource-sharing edge computing solutions to support emerging new services. Moreover, in \cite{kubernetes_resource_bin_packing}, \textit{Kubernetes} introduces a bin-packing model for resource management, leveraging weights that correspond to the ratio of incoming requests to the capacity of each node's resources.
	
	In addition,  from a mathematical point of view, this framework can be extended in future work toward a fully joint optimization model, where task prioritization and resource allocation are solved simultaneously under stochastic and heterogeneous conditions.
	
	Consequently, the proposed framework can be applied on an open-source platform to manage massive IoT local networks through distributed task computing.
	\section{Conclusion}\label{conclusion}
	This work investigates an online and probabilistic bin packing approach to address the challenges posed by uncertain task demand and resource availability in computation tasks. To allocate the required computing resources, a cooperative and distributed scheme is employed.
	By deriving closed-form equations, this approach effectively mitigates the uncertainties associated with task demands, resource availability, task duration, and the presence of SDs.
	By the obtained mathematical transformations, through a bin packing model, we prove that our approach reach the optimal number of utilized bins.
	To employ online bin packing problem  we adopt BF, FF, and NF policies that all of them achieve  the optimal results.
	Moreover, in the case of prioritize task concerning them VoI, we adopt LIFO and FIFO strategies.
	The simulation results show that the proposed task-addressing framework enables local cooperative task computing without the need for a central computing server. 
	The framework delivers a reliable level of service, with an average of four RDs provided for each SD. Furthermore, we analyzed the conditions for the desired system under limited buffer length  based on queening theory. With regard to the aforementioned, the proposed method can facilitate the efficacious management of nascent generation networks.
	This establishes a foundation for achieving the objective outlined in the paper: Managing a network with demand and resource uncertainties while addressing tasks for a massive number of IoT users in a local and cooperative manner.
	\bibliographystyle{ieeetr}
	\bibliography{biblo}
	%%%%%%%%%%%%%%%%%%%%%%%%%%%%%%%%%%%%%%%%%%%%%%%%%%%%%%%%%%%%%%%%%%%%%%%%%%%%%%%%%%%%%%%%%%%%%%%%%%%%%%%%%%%%%%%%%%%%%%%%%%%%%%%%%%%%%%%%%%%%%%%%%%%%%%%%%%%%%%%%%%%%%%%%%%%%%%%%%%%%%%%%%%%%%%%%%%%%%%%%%%$$$$$$$$$$$$$$$$$$$$$$$$$$$$$$$$$$$$$$$
	\section*{APPENDIX A}  \label{A1}
	By considering 
	\eqref{ava1}
	we have:
	\begin{align}
		\Pr\bigg(\overbrace{v^{(t)}_{j}
			- \sum_{i}\delta^{(t)}_{i,j} w^{(t)}_{i}}^{X}\le 0 \bigg)\le \eta_{\text{Ava}},~~~~ \forall j \in\mathcal{J}^{t}, \forall t,
	\end{align}
	where $X$ follows a normal distribution with mean  $\mu_X$ and variance $\sigma^2_X$, defined  as:
	\begin{align}
		X \sim \mathcal{N}\bigg(\overbrace{\mu_{\text{Ser}}-\mu_{\text{In}}\sum_{i}\delta^{(t)}_{i,j}}^{\mu_X},\overbrace{\sigma^2_{\text{Ser}}+\sigma^2_{\text{In}}\sum_{i}(\delta^{(t)}_{i,j})^2}^{\sigma^2_X}\bigg).
	\end{align}
	By introducing a standardized variable $Z=\frac{\left( {X}-\mu_{{X}}\right) }{\sigma_{{X}}}$, the constraint can be rewritten as $\Pr\left(Z\le -\frac{\mu_{{X}}}{\sigma_{{X}}}\right)\le \eta_{\text{Ava}}$. Utilizing the CDF of the standard normal distribution and introducing $\hat{I}_j=\sum\limits_{i}\delta^{(t)}_{i,j}=\sum\limits_{i}(\delta^{(t)}_{i,j})^2$, where $\hat{I}_j$ is greater than 0.
	Accordingly we have,
	$
	\frac{1+\text{{erf}} (\mathfrak{I}(\hat{I}_j))}{2}
	\le \eta_{\text{Ava}},
	$
	where erf(.) denotes the error function and $\mathfrak{I}(\hat{I}_j)= \frac{\mu_{\text{In}}\hat{I}_{j}-\mu_{\text{Ser}}}{\sqrt{2}(\sigma^2_{\text{In}}\hat{I}_{j}+\sigma^2_{\text{Ser}})}$. Notably, since $\text{{erf}}\left(.\right)$ is an increasing function and $\mathfrak{I}(\hat{I}_j)$ first increases and then saturates as $\hat{I}_j$ increases, we can conclude that $\text{{erf}}^{-1}\left(2\eta_{\text{Ava}}-1\right) \ge \left( \frac{\mu_{\text{In}}\hat{I}_j-\mu_{\text{Ser}}}{\sqrt{2}(\sigma^2_{\text{In}}\hat{I}_j+\sigma^2_{\text{Ser}})}\right)$.
	Consequently, by applying the mathematical transformations, the result can be calculated as follows:
	\begin{align}
		\hat{I}_{j}
		\le
		\overbrace{
			\bigg(\frac{\mu_{\text{Ser}}+\sqrt{2}\sigma^2_{\text{Ser}}\text{erf}^{-1}\left(2\eta_{\text{Ava}}-1\right)}{\mu_{\text{In}}-\sqrt{2}\sigma^2_{\text{In}}\text{erf}^{-1}\left(2\eta_{\text{Ava}}-1\right)}\bigg)}^{\mathfrak{C}_{\text{Effective}}(\eta_{\text{Ava}})}, ~~~~\forall j.
	\end{align}
	%%%%%%%%%%%%%%%%%%%%%%%%%%%%%%%%%%%%%%%%%%%%%%%%%%%%%%%%%%%%%%%%%%%%%%%%%%%%%%%%%%%%%%%%%%%%%%%%%%%%%%%%%%%%%%%%%%%%%%%%%%%%%%%%%%%%%%%%%%%%%%%%%%%%%%%%%%%%%%%%%%%%%%%%%%%%%%%%%%%%%%%%%%%%%%%%%%%%%%%%%%$$$$$$$$$$$$$$$$$$$$$$$$$$$$$$$$$$$$$$$
	\section*{APPENDIX B} \label{A2}
	Assume an optimal packing solution differs from the results of First-Fit (FF), Best-Fit (BF), and Next-Fit (NF) algorithms in the bin packing problem with equal-sized bins and objects. By considering an object placed differently in the optimal solution, contradictions arise.
	The FF algorithm places an object in the first bin that can accommodate it. If FF places an object in a bin, no other bin with remaining capacity can fit it, contradicting the assumption that it can fit elsewhere.
	Similarly, the BF algorithm selects the bin with the least remaining capacity for the object. If BF places it in a bin, no other bin with less remaining capacity can fit it, contradicting the assumption.
	The NF algorithm opens a new bin if the object doesn't fit in the current one. If NF places it in a new bin, it couldn't fit in any previous bin, contradicting the assumption.
	Thus, the assumption of a different optimal solution is invalid. FF, BF, and NF yield the same optimal result for equal-sized bins and objects.
	To illustrate bin packing, see Fig. \ref{fig:bin}. Suppose task $i$ is placed differently in the optimal solution and the algorithm's result. In the optimal solution, task $i$ is in bin $j^{*}$, while the algorithm places it in bin $j'$.
	
	If the optimal solution differs, $\delta_{i,j'} = 1$ in the algorithm, and $\delta_{i,j^{*}} = 1$ in the optimal solution, contradicting:
	
	1. For FF, if task $i$ is in bin $j'$, no other bin can accommodate it, contradicting its placement in bin $j^{*}$ in the optimal solution.
	
	2. For BF, if task $i$ is in bin $j'$, no other bin can fit it with less remaining capacity, contradicting its placement in bin $j^{*}$.
	
	3. For NF, if task $i$ is in a new bin $j'$, it couldn't fit in previous bins, contradicting its accommodation in bin $j^{*}$.
	
	These contradictions show the assumption of a different optimal solution is invalid. FF, BF, and NF yield the same optimal result, ensuring the uniqueness of the optimal solution due to the algorithms' consistency and determinism. Any different assumption leads to contradictions, proving the optimal solution aligns with these algorithms.
	\begin{figure}
		\centering
		\includegraphics[width=0.9\linewidth]{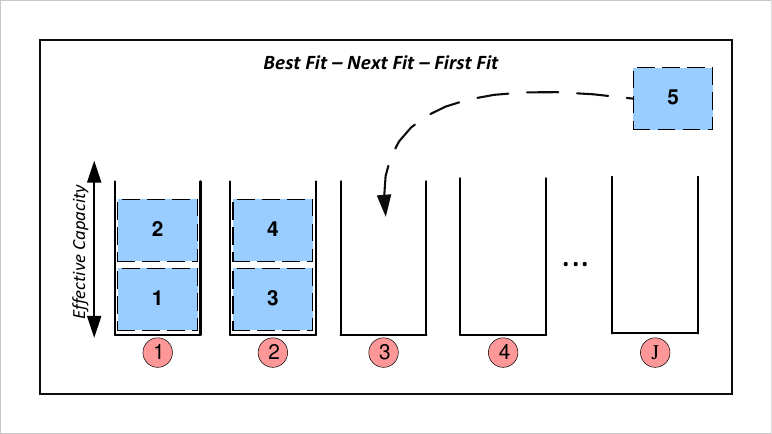}
		\caption{An example of bin packing process under BF, NF, and FF approaches. If the size of the objects is the same and the size of the bins is also the same, the number of bins used in each approach is the same.}
		\label{fig:bin}
	\end{figure}
	%%%%%%%%%%%%%%%%%%%%%%%%%%%%%%%%%%%%%%%%%%%%%%%%%%%%%%%%%%%%%%%%%%%%%%%%%%%%%%%%%%%%%%%%%%%%%%%%%%%%%%%%%%%%%%%$$$$$$$$$$$$$$$$$$$$$$$$$$$$$$$$$$$$$$$
	\section*{APPENDIX C} \label{A3}
	Regarding   \eqref{freshness1}  we can observe the following relationships:
	\begin{align}
		&\exp(-(1-\sum_{j}\delta^{(t)}_{i,j})\frac{(t-\tau_{i})}{c_{\kappa}})\ge \kappa_{\text{th},i},\\
		&(1-\sum_{j}\delta^{(t)}_{i,j})\frac{(t-\tau_{i})}{c_{\kappa}}\le \ln(1/\kappa_{\text{th},i}).
	\end{align}
	Additionally, until $\delta^{(t)}_{i,j}=0$, the following condition holds:
	\begin{align}
		&t\le \tau_{i}+c_{\kappa}\ln(1/\kappa_{\text{th},i}).
	\end{align}
	Hence, after the arrival time $\tau_{i}$, the information remains valuable until the time 
	$ c_{\kappa}\ln(1/\kappa_{\text{th}})$
	elapses.
	
	\begin{figure}
		\centering
		\includegraphics[width=.9\linewidth]{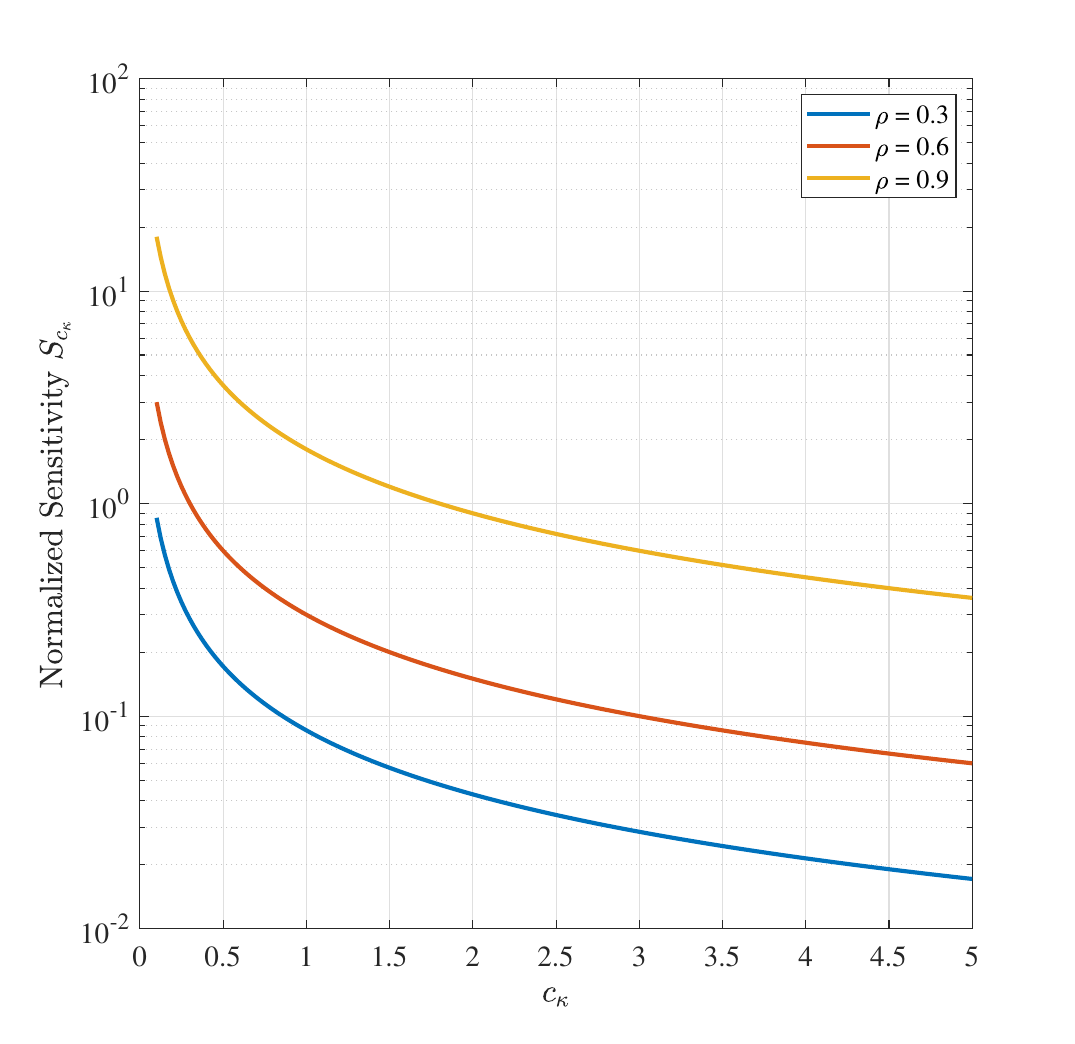}
		\caption{Normalized sensitivity $S_{c_\kappa}$ of VoI versus $c_\kappa$ for different traffic loads $\rho$.}
		\label{fig:ckappa_sensitivity}
	\end{figure}
	\section*{APPENDIX D} \label{A4}
	In this appendix, we analyze the   VoI  of tasks under the \textit{G/M/J/L} queuing model introduced in the main text. Each   SD $j$ has a finite buffer of length $\mathfrak{L}_j$, and incoming tasks from RDs are queued if the SD is busy. Tasks arriving in the network must be processed before their information value decays. The instantaneous value of a task $i$ generated at time $\tau_i$ and observed at time $t$ is modeled by an exponential decay function:
	\begin{align}
		\kappa_i^{(t)} = \exp\Big(-\frac{w_i(t)}{c_\kappa}\Big),
	\end{align}
	where $w_i(t) = t - \tau_i$ denotes the waiting time of task $i$, and $c_\kappa > 0$ is the VoI decay parameter. The sensitivity of $\kappa_i^{(t)}$ with respect to $c_\kappa$ is
	\begin{align}
		\frac{\partial \kappa_i^{(t)}}{\partial c_\kappa} = \frac{w_i(t)}{c_\kappa^2} \exp\Big(-\frac{w_i(t)}{c_\kappa}\Big),
	\end{align}
	indicating that tasks experience higher sensitivity to $c_\kappa$ when the waiting time is long or $c_\kappa$ is small, which is critical in ultra time-sensitive IoT applications.
	Considering the probability of blockage $P_{\text{block}}$ for SDs, as derived in \eqref{block3}, the effective arrival rate of tasks that actually enter the servers is
	\begin{align}
		\lambda_{\text{In, Effective}} = (1-P_{\text{block}})\lambda_{\text{In}}.
	\end{align}
	Using this, the mean waiting time in the system for SD $j$ can be approximated as
	\begin{align}
		T_{\text{Mean Wait}} = \frac{\frac{P_{\text{block}}}{1-P_{\text{block}}}}{J \mathfrak{C}_{\text{Effective}} - \lambda_{\text{In, Effective}}}.
	\end{align}
	Consequently, the expected VoI for a task at SD $j$ is given by
	\begin{align}
		\bar{\kappa}_j \approx \mathbb{E}\Big[\exp\Big(-\frac{W_j}{c_\kappa}\Big)\Big] \approx \exp\Big(-\frac{T_{\text{Mean Wait}}}{c_\kappa}\Big),
	\end{align}
	where $W_j$ denotes the random waiting time of a task. This formulation ensures that the analysis is fully consistent with the limited buffer scenario and variable number of SDs.
	The normalized sensitivity of the mean VoI with respect to the decay parameter is
	\begin{align}
		S_{c_\kappa} = \frac{c_\kappa}{\bar{\kappa}_j} \frac{\partial \bar{\kappa}_j}{\partial c_\kappa} = \frac{T_{\text{Mean Wait}}}{c_\kappa},
	\end{align}
	which shows that higher system load (large $\lambda_{\text{In}}$ or $P_\text{block} \to 1$) or smaller $c_\kappa$ increases sensitivity. Maintaining a minimum acceptable VoI $\kappa_{\rm th}$ requires
	\begin{align}
		\kappa_i^{(t)} \ge \kappa_{\rm th} \quad \Rightarrow \quad w_i(t) \le c_\kappa \ln\Big(\frac{1}{\kappa_{\rm th}}\Big),
	\end{align}
	leading to a feasible design region for the parameter pair $(c_\kappa, \kappa_{\rm th})$:
	\begin{align}
		c_\kappa \ge \frac{T_{\text{Mean Wait}}}{\ln(1/\kappa_{\rm th})}.
	\end{align}
	For practical calibration, $c_\kappa$ can be estimated empirically using historical traces of VoI decay. If $\hat{\kappa}(t)$ denotes the observed VoI after waiting time $t$, then the effective decay parameter is
	\begin{align}
		c_\kappa = -\frac{t}{\ln(\hat{\kappa}(t))}.
	\end{align}
	Applications with stringent freshness requirements, such as medical IoT, will choose smaller $c_\kappa$ and higher $\kappa_{\rm th}$, whereas delay-tolerant applications may adopt larger $c_\kappa$ with more relaxed thresholds.  
	Figure~\ref{fig:ckappa_sensitivity} illustrates the normalized sensitivity $S_{c_\kappa}$ of the VoI with respect to $c_\kappa$ for different traffic loads. The curves provide guidance for selecting $c_\kappa$ values that balance information freshness and system sensitivity under varying network load conditions.
	
\end{document}